\documentclass[sn-mathphys-num]{sn-jnl}
\usepackage{geometry}
\usepackage{multirow}%
\usepackage{amsmath,amssymb,amsfonts}%
\usepackage{amsthm}
\usepackage{mathrsfs}%
\usepackage[title]{appendix}%
\usepackage{xcolor}%
\usepackage{textcomp}%
\usepackage{manyfoot}%
\usepackage{booktabs}%
\usepackage{algorithm2e}
\usepackage{algpseudocode}%
\usepackage{listings}%
\newtheorem{lem}{Lemma}
\newtheorem{thm}{Theorem}
\newtheorem{prop}{Proposition}

\newcommand{\innerthmname}{}

\theoremstyle{definition}

\RestyleAlgo{ruled}
\newcommand\blfootnote[1]{%
  \begingroup
  \renewcommand\thefootnote{}\footnote{#1}%
  \addtocounter{footnote}{-1}%
  \endgroup
}

\begin{document}

\title[Article Title]{HPPK KEM and the Lattice Reconstitution Attack}

\author[1]{\fnm{Daniel} \sur{Johnson}}
\author[2]{\fnm{Randy} \sur{Kuang}}
\author[1]{\fnm{Daniel} \sur{Panario}}

\affil[1]{\orgname{Carleton University}, \city{Ottawa}, \state{Ontario}, \country{Canada}}

\affil[2]{\orgname{Quantropi Inc.}, \city{Ottawa}, \state{Ontario}, \country{Canada}}

\abstract{The HPPK KEM is a cryptographic primitive intended for the post-quantum era, with benchmarked parameter sets appearing to satisfy common NIST security requirements. However, in this paper we show that its related knapsack structure, while resisting a number of well-known attacks, remains vulnerable to a strong key-recovery algorithm. Our classical cryptanalytic algorithm, called the Lattice Reconstitution Attack (LRA), has low-degree polylogarithmic complexity on input parameters and theoretical success probability above 0.86. Experimentally, the LRA even shows deterministic success against parameters well above suggested implementations and in less than 1 second on a common laptop. To recover the security of the HPPK KEM against such attacks, our results suggest double-layered internal encryption as a necessary countermeasure.
}


\maketitle

\section{Introduction}\label{sec1}
\blfootnote{Emails: danieljohnson2@cmail.carleton.ca, randy.kuang@quantropi.com, daniel@math.carleton.ca}

The balance of cryptology is ever shifting between the relative strengths of attack and defense. With the impending threat of quantum computing, severe at least in the abstract, cryptographers worldwide have been working towards an adequate response. There have been numerous propositions for post-quantum secure cryptographic primitives, and particularly for public key cryptosystems (PKCs) and the Key Encapsulation Mechanisms (KEMs) founded upon them. While RSA encryption~\cite{RSA78} has long withstood attackers, it would fall to a successful implementation of Shor's integer factorization algorithm~\cite{shor-1994}. 

The NIST PQC competition had concluded its Round 3~\cite{NIST8413} in 2022 nominating Kyber~\cite{KYBER} as the winning KEM, its standardized form now known as the Module-Lattice-Based KEM~\cite{NIST-MLKEM}. In 2025, however, we also have the addition of the Hamming Quasi-Cyclic KEM~\cite{NIST-HQC} to standardized defenses. 

Though, even as late as NIST Round 3 finalists, confidence in the Supersingular Isogeny Diffie–Hellman was undermined by an apparent polynomial time attack by Robert~\cite{sidh-broken1}. Castryck and Decru streamlined this logic for a successful key recovery attack~\cite{SIDH-broken}, breaking NIST security level V in less than 2 hours with only a standard laptop. And thus worldwide cryptographic research has continued with attitudes of prudence and vigilance, laboring continuously, to withstand further possible security breaches and future advances in general cryptanalytic methodology.

Aside from the conspicuous NIST competitors, there are independent efforts among others to construct demonstrably secure primitives, many of which are lattice-based (as the ML-KEM). In 2024, Amirkhanova et al.~\cite{elgamal} have worked to incorporate lattices into the classical ElGamal framework, whereas Cheon et al. have continued along the lines of SABER~\cite{saber} to develop SMAUG~\cite{smaug}.

The HPPK KEM is another creation, published by Kuang and Perepachaenko in 2023~\cite{kuang2023-HPPK-KEM}. Proposed as suitable for NIST security levels I, III and V with benchmarked implementations, the HPPK KEM compares positively against its NIST competitors for computational efficiency and memory usage. The relative simplicity of its mathematical definitions could also have permitted more straightforward security arguments. There is also an HPPK Digital Signature scheme built on a similar philosophy, though diverging algebraically via use of the nonlinear floor function~\cite{kuang2024-hppk-ds}.

Moreover, rather than the frequent Learning With Errors and lattice framework the HPPK KEM's security is relatable to a number of NP-Complete problems, notably the Modular Diophantine Equation Problem (for example, in~\cite{natcomp}), but also the difficulty of finding pre-images for an unknown and uniformly random permutation of sets. In essence, this KEM's intention is to bring the strength of Shannon perfect secrecy~\cite{Shannon} into the domain of asymmetric cryptography. 

Formal security evaluations of the HPPK KEM center about one essential parameter: a prime number $p$, chosen relatively large. The smallest case intended for implementation uses $p$ of 32 bits, with 48-bit and 64-bit designs also constructed after the same pattern for NIST security levels I, III and V, respectively.

The minimum security of message recovery, as given in~\cite{kuang2023-HPPK-KEM}, was assessed as a fully nondeterministic $\mathcal{O}(p)$, with one private/public key pair used for encrypting each of four random session keys in the given implementation circumstance. This would suggest a final message recovery in nondeterministic time $\mathcal{O}(p^4)$. Key recovery is similarly given a computational complexity of $\mathcal{O}(p^4)$.

Yet the HPPK KEM can also be placed within the well-studied milieu of knapsack cryptosystems, having a number of formal similarities with the 1978 Merkle-Hellman scheme~\cite{MerkleHellman}. At the very least, then, practical implementation requires HPPK avoid susceptibility to key-recovery attacks after the pattern of Shamir's original efforts~\cite{Shamirbreak}. Further, HPPK need somehow defy the cryptanalysis of the Qu-Vanstone scheme~\cite{quvans} by Ngu{\^e}n and Stern in 1997~\cite{phongorthog} with their use of orthogonal complements within lattices. HPPK need likewise resist these same two authors' methods of 2005~\cite{phonglowweight}, which transfer certain knapsack encryption problems into the domain of the short-vector and closest-vector problem for plaintext recovery. Such methods, operating in polynomial time, have appeared even as recently as 2020 with Coron and Gini~\cite{coronpolynomialtime} whose algorithm executes in the range of hours. And for one more potential and broadly known threat, we have the (so-called) LLL Knapsack Plaintext Attack (LLL-KPA) of~\cite{mstamplll}, a polynomial time algorithm which closes the space against knapsack schemes even more tightly.

While the peculiar structure of the HPPK KEM is indeed sufficiently defensible against these methods, it nevertheless allows the adaptations of our novel Lattice Reconstitution Attack (LRA), granting key-recovery with high probability in classical time $\mathcal{O}((\log p)^3)$. As alongside commonplace integer operations with complexity $\mathcal{O}((\log p)^2)$, the LRA's heaviest steps are a constant number of executions for LLL lattice reduction~\cite{LLL} on low-dimensional matrices with coefficients of size about $p^2$, thus giving the stated complexity.

The LRA can be run on a single CPU and keys have been successfully broken for cases of $p$ up to 256 bits in under 1 second with (at present) flawless success. This attack is also of space complexity $\mathcal{O}(\log p)$ with only some small constant number of mathematical objects stored throughout for the attack's full execution. 

Following this cryptanalysis, it is nevertheless our conviction that, implementation flaws aside, the HPPK KEM's essential premise $-$ of trusting to Shannon perfect secrecy, having public information ambiguously representing secret information with true uniform randomness $-$ holds promise and deserves further investigation.  

Given the challenges of demonstrating the worth of any encryption scheme, it would be invariably of benefit for the cryptographic community to innovate, contemplate and test other such philosophic bases for information security as attempted with the HPPK KEM. 

This paper proceeds with the following structure. Section~\ref{sec2} contains brief statements of our theoretical results, including a major theorem on the success and complexity of the LRA along with all experimental data. Section~\ref{sec3} details the mathematical background of the HPPK KEM. Section~\ref{sec:previousattacks} gives our reasoning for the general insufficiency of previous attack strategies versus HPPK while motivating our own further developments. In Section~\ref{sec4}, we move into the true heart of our paper, as concerning the LRA. Beginning with an overview (\ref{sec:overv}), afterwards a full execution of a toy example (\ref{sec:toy}). Section~\ref{sec:LRA-depth} contains formal descriptions of major theoretical and algorithmic components (\ref{sec:discrim} to~\ref{sec:finsteps}) including detailed proofs for their effectiveness. Section~\ref{sec:finsteps} contains, moreover, the culminating proof and assembly of these components as the finalized LRA, denoted $\mathcal{A}_{LRA}$ and given as Algorithm~\ref{a1}. We conclude with Section~\ref{sec5}, here also giving suggestions for further research and indicating a possible mitigation strategy for the HPPK KEM.

\section{Results}\label{sec2}
We first briefly cite the contents of Section~\ref{sec:previousattacks}: as showing the HPPK KEM has no demonstrable vulnerability to the above-mentioned Shamir-style attacks, knapsack-to-lattice and previous orthogonal-basis reduction methods. 

Still, we prove that the LLL-KPA must be taken seriously as it effectively reduces ciphertext security from $\mathcal{O}(p^4)$ to $\mathcal{O}(p)$ (cf. Proposition~\ref{thm:HppkLLLKMA}). While a modest increase of HPPK's internal parameters could be an acceptable cryptographic response, we do not focus too greatly on such related numeric details.

As indeed, the LRA gives a much stronger reduction than such a response fixes for any practical allowance of memory. We thus present our summary findings for both theoretical and experimental levels in Theorem 4 (at last proven in Section~\ref{sec:finsteps}) and Table 1, respectively.

\textbf{Theorem 4. \textit{(The LRA)}} \textit{Algorithm~\ref{a1}, $\mathcal{A}_{LRA}$, succeeds vs the HPPK KEM with probability $\mathcal{P}_{LRA}\geq0.86$, and tending to 1 as $p\rightarrow\infty$ in computational time $\mathcal{O}((\log p)^3)$ and memory $\mathcal{O}(\log p)$.}

Table 1 is populated by executing the LRA on 5000 randomly generated HPPK public keys for each choice of $p$. We used a single laptop with 3.80GHz computing power and 32GB RAM, and our SageMath code can be found at~\cite{LRAhppksage}.  

The success probability was 1, as in the column ``$\mathcal{P}[$success]''. As discussed later (Theorem~\ref{thm:Zrec} of Section~\ref{sec:opsFp}), we judge success once having acquired two 2-dimensional lattice bases, denoted $\{\bar{Z}_1^L,\bar{Z}_2^L\}$ and $\{\bar{Z}_1^R,\bar{Z}_2^R\}$, wherein we need only guess a total four rational constants with both numerator and denominator no greater than $4\log\log p$. 

Guessing the correct constants for these two lattice bases is the final step of the LRA which does not have trivially provable complexity or success probability; all remaining secret information may be recovered deterministically and efficiently from this point.  

The four bit-lengths of $p$ are chosen to show the success of the LRA does not diminish even with huge parameter increases. As the largest HPPK KEM implementation case originally suggested was with $p$ of bit-length $64$, we believe this is conclusive evidence that significant structural changes are necessary to create a secure HPPK variant. 

\begin{table}
    \centering
    \caption{LRA vs HPPK Experimental Tests}
    \begin{tabular}{c|c|c}
         $\lceil\log p\rceil$&$\mathcal{P}$[success]  & Mean Runtime $(s)$ \\
         \hline
         64&1&0.052\\
         128&1&0.092\\
         192&1&0.376\\
         256&1&0.276\\
    \end{tabular}
    \label{table1}
\end{table}
Though $p$ of bit-length 192 has a mean runtime greater than $p$ of bit-length 256, we suspect this results only from internal programming inconsistencies in how SageMath handles varying orders of magnitude. In any case, this phenomenon does not discredit the effectiveness of the LRA.

\section{The HPPK Key Encapsulation Mechanism}\label{sec3}
This section introduces the basics necessary for discussing the HPPK PKC and developing our novel LRA. The HPPK KEM is a straightforward application of the expected transformation protocol for PKCs. 

\subsection{Setup and Notation}
Before defining the HPPK PKC (and KEM) we establish most of our paper's specific notation. Thus let $\pi:\mathbb{Z}^m\rightarrow\mathbb{F}_p^m$ and $I:\mathbb{F}_p^m\rightarrow\mathbb{Z}^m$ be the homomorphic ring projection and set injection, respectively, for any $m\in\mathbb{Z}^+$. In general we will abuse notation with functions that extend obviously over multiple coordinates, always using the same functional symbol in any case.

We also define $\mathcal{E}:\mathbb{F}_p\times\mathbb{Z}^2\rightarrow\mathbb{Z}$ by $\mathcal{E}(z,r,t)=(r\cdot I(z))\bmod t$. We can naturally extend $\mathcal{E}$ to inputs of $\bar{z}\in\mathbb{F}_p^m$ or $\psi\in\mathbb{F}_p[x_1,...,x_m]$. Here the overbar denotes the coefficient vector of a multivariate polynomial over any ring, whose ordering will be specified in context.   

Moreover, if there exists some $h\in\mathbb{Z}$ such that $rh\bmod t=1$ (a modular inverse of $r$), then $\mathcal{E}$ is likewise invertible over its entire image. Formally, for fixed $r$ and $t$, this is accomplished by $\mathcal{D}:\mathcal{E}\left(\mathbb{F}_p,r,t\right)\rightarrow \mathbb{F}_p$ given as $\mathcal{D}(z)=\pi(h\cdot z\bmod t)$ which can be likewise extended to inputs of multivariate polynomials or vectors, analogously to $\mathcal{E}$.

From this point our logarithms are always taken base 2, so that we write ``$\log p$'' for ``$\log_2 p$''. For brevity, let $X_\mathbb{Z}=X\cap\mathbb{Z}$ and $\mathbb{I}_n=[1,n)_\mathbb{Z}$ be the half-open integer interval from 1 to $n$.

For statistical considerations, we write $``a_1,...,a_n\stackrel{\$}{\leftarrow} X"$  to indicate that elements $a_1,...,a_n$ are drawn with uniform randomness from the set $X$. We use the symbol ``$\mathcal{P}"$ to denote some probability defined within a specific context. Also, for $a,b\in\mathbb{Z}$ we write $``a\sim b"$ to indicate that $a$ is of the same order as $b$, where for this paper the technical definition is $|b|\in\left[|a|\cdot(\log p)^{-1},|a|\cdot\log p\right]$ or vice versa. In general it will be treated as an equality sign, knowing that statistical properties of random multiplications, divisions and integer additions carry effectively as $p$ increases asymptotically (as considering the Law of Large Numbers).

Regarding modules and lattices, let $\mathcal{M}(\mathbb{Z},n\times m)$ be the set of $n\times m$ integer matrices where, whenever $N\in\mathcal{M}(\mathbb{Z},n\times m)$, let $N_i$ be the $i$-th row of $N$. For either $W\in\mathcal{M}(\mathbb{Z},n\times m)$ or $W\subset\mathbb{Z}^m$, let $\mathcal{L}(W)$ denote the minimal lattice (with respect to set-inclusion) that can represent all rows or elements of $W$, respectively; in general our lattice operations are oriented with respect to rows, not columns. For $\bar{u},\bar{v}\in\mathbb{Z}^m$ let ``$\mathbf{proj}_{\bar{u}}(\bar{v})$'' be the orthogonal projection of $\bar{v}$ onto $\bar{u}$, whereas ``$\bar{u}\bullet\bar{v}$'' denotes the standard dot-product and $||\bar{u}||$ the Euclidean norm. 

Lastly, and quite specifically to the LRA, as HPPK keys (public and private) split into two nearly independent halves that are both effectively vectors of vectors, we use a superscript of ``$L$'' or ``$R$'' when distinguishing between (so-called) left and right key-halves; the ordering, however, is unimportant.

\subsection{HPPK PKC Review}\label{sec:hppkrev}
We now define the Hidden Polynomial Public Key Cryptosystem, as given in~\cite{kuang2023-HPPK-KEM}. Within the original paper are all mathematical justifications of parameter choices and that it operates correctly as a cryptographic primitive.

\begin{enumerate}
    \item[] \textbf{HPPK PKC Definition}
    
    \item \textbf{Universal parameters:}
    
    Prime number $p$, the integer interval $T=[t_{\ell},t_{u}]_\mathbb{Z}$, where $t_{\ell}=2^{2\log p+6}$, $t_{u}=2t_\ell$. 
    
    \item \textbf{Private key:}

    For $X\in\{L,R\}$ and $1\leq j\leq4$ we draw $\gamma^X_{1},\gamma^X_{2},\delta_j\stackrel{\$}{\leftarrow} \mathbb{F}_p$ then let $\phi^X(x)=\gamma^X_{1}x+\gamma^X_{2}$ and $B(x,y_1,y_2)=(\delta_{1}+\delta_{2}x)y_1+(\delta_{3}+\delta_4x)y_2$ to give $\Psi^X\in\mathbb{F}_p[x,y_1,y_2]$ computed as $\Psi^X=\phi^X\cdot B$. Call these $\Psi^X$ the total secret polynomials.
    
    Drawing $t^X\stackrel{\$}{\leftarrow} T$ we then select $r^X\stackrel{\$}{\leftarrow} \left(1,t^X\right)_\mathbb{Z}$ until $\gcd\left(r^X,t^X\right)=1$, thus ensuring there exists some $h^X\in\mathbb{Z}$ such that $h^Xr^X=1\bmod t^X$.

    The private key is $sk=\left(\phi^L(x),h^L,t^L,\phi^R(x),h^R,t^R\right)$.

    \item \textbf{Public key:}
    
    For $X\in\{L,R\}$, let $P^X\in \mathbb{Z}[x,y_1,y_2]$ be as $P^X=\mathcal{E}(\Psi^X,r^X,t^X)$.
    
    The final public key is $pk=(P^L,P^R)$.
\end{enumerate}
For this paper we make overall greater use of the the total secret polynomials $\Psi^X$ rather than $\phi^X$, and so along with the public polynomials $P^X$. To represent these objects conveniently for parallel considerations in vector form, we give lexicographic coefficient labels as 
\begin{align*}
\Psi^X(x,y_1,y_2)&=(\Psi^X_1+\Psi^X_2x+\Psi^X_3x^2)y_1+(\Psi^X_4+\Psi^X_5x+\Psi^X_6x^2)y_2,\\ 
P^X(x,y_1,y_2)&=(P^X_1+P^X_2x+P^X_3x^2)y_1+(P^X_4+P^X_5x+P^X_6x^2)y_2.
\end{align*}

We also define $\hat{\delta}_i(x)\in\mathbb{F}_p[x]$ to be the univariate polynomial associated with $y_i$ for $i=1,2$ so that indeed $B=\hat{\delta}_1(x)y_1+\hat{\delta}_2(x)y_2$. As in the original paper~\cite{kuang2023-HPPK-KEM}, the total number of noise variables $y_i$ with $1\leq i\leq \ell$ can be increased without compromising HPPK's functionality. Such choices concern tradeoffs of security versus computational resource use; though only $\ell=2$ and $\ell=3$ are given as suggested implementation cases as being the apparent minimum for acceptable security. To similar ends, the polynomial degree of the $\hat{\delta}_i(x)$ can also be increased above 1, though 1 is the suggested choice for overall efficiency's sake.

Observe that, as $\deg(\hat{\delta}_i(x))=1$ then by substituting $y_1=1$ and $y_2=x^3$ we can obtain the univariate polynomial $\Psi^X(x,1,x^3)\in\mathbb{F}_p[x]$ which exactly retains all coefficients of $\Psi^X(x,y_1,y_2)$. Certainly $\Psi^X(x,1,x^3)=\phi^X(x)B(x,1,x^3)$; this univariate form will be useful in formulating the LRA.

For another useful observation note that, defining the integer vector $\bar{S}=I(\bar{\Psi})$, the public key has an equivalent representation of $\bar{P}^X=r^X\bar{S}^X\bmod t^X$.

Denoting the public key-space by $\mathcal{PK}_{HPPK}$, the encryption function is thus defined as $\mathcal{A}_{ENC-HPPK}:\mathcal{PK}_{HPPK}\times\mathbb{F}_p^3\rightarrow\mathbb{Z}^2$ with 

$\mathcal{A}_{ENC-HPPK}(pk,m,n_1,n_2)=(C^L,C^R)$ such that
\begin{equation*}
C^X=\sum\limits_{k=1}^3\left[P^X_{k}\cdot I(m^{k-1}n_1)+P^X_{k+3}\cdot I(m^{k-1}n_2)\right].
\end{equation*}

Similarly, for the secret key-space $\mathcal{SK}_{HPPK}$, the decryption function is 

$\mathcal{A}_{DEC-HPPK}:\mathcal{SK}_{HPPK}\times\mathbb{Z}^2\rightarrow\mathbb{F}_p$ with $\mathcal{A}_{DEC-HPPK}(sk,C^L,C^R)=x_0$, where $x_0$ is the unique solution for $x$ within the $\mathbb{F}_p[x,y_1,y_2]$ equation
\begin{equation}\label{polydivfact}
\frac{\Psi^L(x,y_1,y_2)}{\Psi^R(x,y_1,y_2)}=\frac{\phi^L(x)}{\phi^R(x)}=\frac{\mathcal{D}^L(C^L)}{\mathcal{D}^R(C^R)}.    
\end{equation}

For implementation as a KEM, four distinct key-pairs would be used to encrypt and decrypt four separate uniformly random seeds from $\mathbb{F}_p$ to obtain one symmetric session key of proper length. Hence, alongside 128-bit AES symmetric encryption~\cite{NIST-AES},  four concatenated ``messages'' would suffice for using the smallest suggested $\log p=32$ for HPPK.

For a key-recovery attack, if both $t^X$ and $r^X$ are guessed correctly the $\Psi^X$ are recoverable in deterministic polynomial time which, by Equation~\eqref{polydivfact}, are equally useful as the $\phi^X$ for decryption. Relating a decomposition of the HPPK private $\Psi^X$'s to the NP-Complete Modular Diophantine Equation Problem along with uniform selection of secret variables, security is assessed as against brute force searching. Since $t^X>p^{2}$ and $t^X>r^X>1$, asymptotically this is judged roughly $\mathcal{O}(p^4)$.

\subsection{Heuristic Assumptions}

To avoid excess focus on nuanced probabilistic considerations that have ultimately trivial impact on this paper's analyses of HPPK, we use three special heuristics.
\begin{itemize}
    \item \textbf{Heuristic 1: (Uniform Bezout Constants)} The extended Euclidean algorithm operating upon independently chosen $m,n\in\mathbb{N}$ with $m\sim n$ gives Bezout constants for $\gcd(m,n)=am+bn$ with $a\sim b\sim m\sim n$. 
    \item \textbf{Heuristic 2: (Uniform Modular Multiplication)} For $a,n\in\mathbb{N}$, not necessarily prime, with $\gcd(a,n)=1$ and $b\stackrel{\$}{\leftarrow}\mathbb{Z}_n$ we have $ab\stackrel{\$}{\leftarrow}\mathbb{Z}_n$. 
    \item \textbf{Heuristic 3: (Minimal Greatest Common Divisors)} For $a,b\stackrel{\$}{\leftarrow}\mathbb{I}_n$ with $n\in\mathbb{N}$ we have $\gcd(a,b)\sim1$.
\end{itemize} 
We observe that Heuristics 1 and 2 are rough generalizations of similar statements for finite fields regarding distribution of inverses and results of multiplication, formally relying upon the Pigeonhole Principle for Heuristic 1 and~\cite{abrams2004} for Heuristic 2.  

To justify Heuristic 3, from~\cite{CHIDAMBARASWAMY1987237} we know for $a,b\stackrel{\$}{\leftarrow}\mathbb{Z}$ that $\gcd(a,b)=1$ with probability $\frac{\pi^2}{6}\geq 0.607$ and, moreover, $g=\gcd(a,b)\leq\log p$ with probability 
\begin{equation}\label{pgcd}
\mathcal{P}_{\gcd\leq\log p}=\sum_{g\leq\log p}\frac{6g^{-2}}{\pi^2}\geq\frac{6}{\pi^2}\left(\frac{\pi^2}{6}-\frac{1}{\log p}\right)=1-\frac{6}{\pi^2}\log p^{-1}
\end{equation}
where $\mathcal{P}_{\gcd\leq\log p}\rightarrow1$ as $p\rightarrow\infty$ since $\log p$ is increasing, though even the minimum HPPK implementation case with 32-bit $p$ gives $\mathcal{P}_{\gcd\leq\log p}\geq0.939$, entirely sufficient for our purposes. Indeed, all probabilistic divergences within our heuristics go to zero asymptotically. 

In conjunction with these three heuristics, we use the following lemma to help judge the asymptotic behaviour of the LRA.
\begin{lem}\label{lem:heuristiclem1}\textbf{(Asymptotic Values)} \textbf{(1)} For any $\bar{u}\stackrel{\$}{\leftarrow}\mathbb{I}_n^6$, we have $||\bar{u}||\sim n$. \textbf{(2)} For public half-key coefficients $P^X_i,P^X_j$ and $a,b\in\mathbb{Z}$ such that $aP_i+bP_j=\gcd(P^X_i,P^X_j)$, then $a\sim b\sim p^2$.  
\end{lem}
\begin{proof}
For \textbf{(1)}, given $u_i\stackrel{\$}{\leftarrow}\mathbb{I}_n$ we know by uniform randomness that $u_i\geq \frac{n}{\log p}$ with probability $\mathcal{P}_1=1-1/\log p$. Hence we have, even substituting $\log p=32$, that $\mathcal{P}_1\geq0.96$ and moreover $\mathcal{P}_{tot}=1-(1-\mathcal{P}_1)^6\rightarrow1$ as $p\rightarrow\infty$. 

For \textbf{(2)}, as $t\geq2^6p^2$ we expect, with Heuristic 2, that any $P^X_i=r^XS^X_i\bmod t^X\geq \frac{p^2}{\log p}$ with probability $\mathcal{P}=(2^6p^2-\frac{p^2}{\log p})/2^6p^2=1-1/(2^6\log p)\rightarrow1$ as $p\rightarrow\infty$. Yet always $P^X_i<t$, so that $P^X_j\sim P^X_i\sim p^2$. Hence by Heuristic 1 we obtain $a\sim b\sim p^2$.
\end{proof} 

With the above setup in place, we approach some of the strongest previous results of cryptanalytic research and adjudge their relevance to the HPPK KEM.

\section{Previous Knapsack Cryptanalysis: Now Against HPPK}\label{sec:previousattacks} 
For this section we consider a more generic circumstance of knapsack schemes with public vectors $\bar{P}\in\mathbb{Z}^n$ and secret vectors $\bar{S}\in\mathbb{Z}^n$ for some $n\in\mathbb{N}$, with the added allowance (as with HPPK) that we might have multiple such vectors for a given public/private key. 
\subsection{Several Strong Knapsack Attacks, as Ineffective but Relevant}
We begin stating the famous key-recovery attack of Shamir~\cite{Shamirbreak} that discredited Merkle-Hellman cannot of itself approach HPPK. After all, the Merkle-Hellman scheme defines $\bar{S}$ having a highly special property of being ``super-increasing''. That is, $S_k>\sum^{k-1}_{j=1}S_\ell$ for every $2\leq k\leq n$. This property is essential for a Shamir-style attack, and yet for HPPK the $S^X_k$ are chosen at uniform random so will have negligible chance of it. 

Moving on to the studies of~\cite{phonglowweight}, they concern questions of the ``density'' of the knapsack, as a relation of either $|P_i|$ or $|S_i|$ to $n$ and go on to define the related concept of ``pseudo-density'' and discuss knapsacks with messages of low (Hamming) weight. But for these approaches, HPPK sidesteps all such questions and vulnerabilities by making use of two knapsack equations as inverted by polynomial division $-$ rather than the typical single knapsack equation of numerous other schemes. 

More specifically, referencing the above paper's specific equations, for its methods to possess provable relevance against the given knapsack scheme they assume and require their variable $k:=\sum_{i=1}^nm_i\ll n/2$, except $k\sim p\geq2^{31}\gg 3=n/2$ for HPPK. Moreover, for their pseudo-density, denoted $\kappa$, listed as hopefully $\kappa\leq1$ or at least $\kappa\approx 1$, we have in the case of HPPK that $\kappa\sim p/\log p\gg 1$. 

There is also the potential application of~\cite{phongorthog} with orthogonal matrix reduction, except its effective limit versus knapsack schemes is for $n>50$, whereas for HPPK $n=6$. It is, moreover, observed here that the greater share of cryptanalytic work typically remains to be done even after such an orthogonal basis reduction has been achieved.

However, even if the above methods are of themselves insufficient as is, we will show that~\cite{Shamirbreak} retains solid relevance in the opening steps of the LRA. We also use extended greatest common divisor computations of public key coefficients like~\cite{phonglowweight}, except instead our purpose is to effect an orthogonal matrix basis reduction as found in~\cite{phongorthog} in a way better suited to much smaller $n$. 

Nevertheless, of previous attacks there is at least one directly relevant with only simple adaptations: namely, the LLL-KPA.  
\subsection{The LLL Knapsack Plaintext Attack, Partially Effective}

While not fundamentally breaking HPPK this attack does give a nontrivial security reduction against encrypted plaintexts, so is explored here in greater detail. 

Otherwise unnamed in~\cite{mstamplll}, we begin our discussion in a more generic knapsack circumstance where $\bar{P},\bar{m}\in\mathbb{Z}^n$ and $C=\bar{P}\bullet\bar{m}$. For the LLL-KPA's first step we thus define the zero-augmented plaintext vector as $\bar{m}'\in\mathbb{Z}^{n+1}$ as $m'_j=m_j$ for $1\leq j\leq n$ and $m_{n+1}=0$. We can then define the augmented generating matrix $M_A$ for a lattice $\mathcal{L}_A=\mathcal{L}(M_A)\subseteq\mathbb{Z}^{n+1}$ as
\begin{equation}\label{eq:LLL-KPA}
M_A=\left[
\begin{matrix}
1&0&0&\hdots&0&0&P_{1}\\
0&1&0&\hdots&0&0&P_{2}\\
0&0&1&&0&0&P_{3}\\
\vdots&\vdots&&\ddots&&\vdots&\vdots\\
0&0&0&&1&0&P_{n-1}\\
0&0&0&\hdots&0&1&P_n\\
0&0&0&\hdots&0&0&-C\\
\end{matrix}
\right].    
\end{equation}

Evidently, being lower triangular with 1's on the diagonal except for $-C$, $\det(M_A)=\det(\mathcal{L}_A)=-C$, and hence LLL reduction gives that the shortest vector in $\mathcal{L}_A$ has the (minimal) norm of $\lambda_A\sim C^{\frac{1}{n+1}}$. Moreover, if $C^{\frac{1}{n+1}}\sim||\bar{m}'||$, then with a strong probability $\bar{m}'$ sits clearly among the rows of $M_L:=LLL(\mathcal{L}_A)$. Though even if we cannot directly read $\bar{m}'$ from $M_L$, the equation $\bar{w}M_L=\bar{m}'$ must still be soluble for some $\bar{v}\in\
\mathbb{Z}^{n+1}$, so one might afterwards and successfully perform an unstructured search. 

While always possible, this searching is inefficient whenever $\sum_{j=1}^{n+1}\log|w_j|$ exceeds the expected bits for the given security threshold (e.g., 128 for NIST level I). Yet this is precisely what happens versus HPPK if we merely reduce the individual $\mathcal{L}_A^X$, as constructed via $C^X$ and $\bar{P}^X$ for either $X\in\{L,R\}$. Considering, rather, the intersected lattice $\mathcal{L}_{A\cap}=\mathcal{L}^L_A\cap\mathcal{L}^R_A$ the attack becomes far more dangerous, as described below.

To which end, we move into generalizations of HPPK that suggest an effective response to the LLL-KPA. For, as mentioned in Section~\ref{sec:hppkrev}, this KEM remains functional with increase in either the degrees of inner polynomials $\hat{\delta}_i(x)$ for $B(x,y_1,y_2)$ or the number of variables $y_i$. Doing so will predictably increase the length of public, private, ciphertext and message vectors. Thus let $\bar{P}^X,\bar{S}^X,\bar{C}^X,\bar{m}\in\mathbb{Z}^n$ for the resultant $n\in\mathbb{Z}$, where the original specifications indeed imply $n=6$; we prove the following result. 

\begin{prop}\label{thm:HppkLLLKMA}
Let the HPPK KEM have $1\leq i\leq \ell$ noise variables $y_i$ and $\deg(\hat{\delta}_i(x))=m$, then: 
\begin{enumerate}
    \item If $\ell=2$ and $m=1$, then the LLL-KPA reduces plaintext security from $\mathcal{O}(p^4)$ to $\mathcal{O}(p)$.
    \item If $\ell\geq3$ and $m\geq2$, then the LLL-KPA gives no plaintext security reduction.
\end{enumerate}

\end{prop}
\begin{proof}
We begin by providing further setup for both cases 1 and 2. Given that HPPK ciphertexts are actually pairs $(C^L,C^R)\in\mathbb{Z}^2$ this allows for the unfortunate symmetry that $\bar{m}'\in\mathcal{L}_{A\cap}=\mathcal{L}^L_A\cap\mathcal{L}_A^R\subseteq\mathbb{Z}^{n+1}$. Yet the determinant of the intersection is minimally the least common multiple of the determinants of the two intersected lattices and so, maximally in HPPK's disfavour, simply the product. Therefore assume $\det(\mathcal{L}_{A\cap})=\det(\mathcal{L}_A^L)\cdot\det(\mathcal{L}_A^R)$.

Now as HPPK chooses $t\sim p^{2}$ and message vectors $\bar{m}\in\mathbb{I}_p^n$, practical choices of $n$ give $C^X=\bar{P}^X\bullet\bar{m}\sim t\cdot p\sim p^{3}$. Hence, by Equation~\eqref{eq:LLL-KPA}, $\det(\mathcal{L}_A^X)=-C^X\sim p^{3}$ and moreover $\det(\mathcal{L}_{A\cap})\sim p^{6}$.

Using a common result on lattices concerning the fundamental parallellepiped, we approximate the total number of possible augmented message elements $\bar{m}'_{po}\in\mathcal{L}_{A\cap}$ by $||\bar{m}'_{po}||\leq p$ by $V_n=[\pi^{n/2}\cdot p^n]/[\det(\mathcal{L}_{A\cap})\cdot\mathrm{\Gamma}(1+n/2)]$; the symbol ``$\mathrm{\Gamma}$'' here denoting the factorial extension Gamma function. 

Hence, given a fixed $n$ small relative to $p$ and using $\det(\mathcal{L}_{A\cap})\sim p^6$, we obtain $V_n\sim p^{n-5}$. 

So for case 1 with $\ell=1$, $m=2$ and so $n=6$ we get $V_6\sim p$. But along with bruteforce searching for $\bar{m}'\in\mathcal{L}_{A\cap}$ we can independently execute, test and confirm these values each of four HPPK public-key and ciphertext components. As, defining the matrix $M_{L\cap}=LLL(M_{A\cap})$, by iterating through integer linear combinations of its rows we can exhaustively generate $\bar{m}'_{po}\in\mathcal{L}_{A\cap}$ such that $||\bar{m}'_{po}||<p$. For any such $\bar{m}'_{po}$ we can rapidly check if $\bar{P}^X\bullet\bar{m}'_{po}=C^X$, and that $\bar{m}'_{po}$ satisfies the restrictive trivariate polynomial symmetries of $\bar{m}'$ with also $m'_{n+1}=0$. This gives an overall plaintext security reduction to $\mathcal{O}(p)$ for a complete session key of bit-length $\log(p^4)$. 

We thus need at least $V_n\sim p^4$, which is still accomplished for the minimal $\ell=3,m=2$ for case 2 giving $n=12$ with $V_{12}\sim p^7$.

\end{proof}

Indeed the minimal amendation of $\ell=3$ and $m=2$ raises the overall memory usage of every iterative internal execution of HPPK by 2, for both public and private keys. Hence this scheme's already efficient computational resource usage has room for just such a response. We might also increase the bit-length of $p$ by 4, entirely foregoing HPPK's iterative four-time execution for a single session key, with an acceptable overall increase for interim computational resources.  

But regardless of which particular choices of $\ell,m$ and $p$ are optimal, we eventually show these simple remediations against the LLL-KPA will not suffice versus the LRA.
 
\section{The Lattice Reconstitution Attack: High Level Analysis}\label{sec4}

As most of our theory applies and algorithmic operations are executed identically in parallel to both left and right key-halves, henceforth for readability we drop the $L,R$ and $X$ superscripts, until the distinction matters.

We now motivate the LRA proper by directly investigating HPPK's essential public key equation ``$P=\mathcal{E}(\Psi,r,t)$'' and the equivalent statement ``$\bar{P}=r\bar{S}\bmod t$''. However, then, for $1\leq j\leq 6$, there is exactly one non-negative multiple of $t$ that subtracts to equal $P_j=rS_{j}\bmod t$ which (as Shamir noted in~\cite{Shamirbreak}) implies the existence of a unique vector $\bar{K}\in\mathbb{N}^6$ such that $\bar{P}=r\bar{S}-t\bar{K}$.

Hence the key-half $\bar{P}$ belongs to a lattice, denoted $\mathcal{L}_S$, having basis $\mathcal{B}_S=\{\bar{S},\bar{K}\}$ that is effectively always two dimensional. The LRA takes advantage of this implicit lattice structure, using $\bar{P}$ to rapidly and uniquely recover an equivalent echelon form basis $\mathcal{B}_E=\{\bar{E}_1,\bar{E}_2\}$ for each $\mathcal{L}_S$. Knowing $\mathcal{B}_E$, we can use the factorizability of the private polynomial $\Psi(x,1,x^3)=\phi(x)B(x,1,x^3)$ and strategically switch between finite field and integer vector representations to efficiently determine all secret components (as described precisely below). 

It may seem inconsistent that one vector, $\bar{P}$, is sufficient to uniquely determine a given rank 2 lattice, $\mathcal{L}_S$, that it belongs to. However, our present circumstance has a number of peculiar symmetries that allow for the LRA, which the following theorem shows.

\begin{thm}\label{thm:secretlattice}
\textbf{(Secret Lattice Properties)} With overwhelming probability, 

$\mathbf{(1)}$ $\mathcal{L}_S=\mathcal{L}(\{\bar{S},\bar{K}\})$ is a lattice of rank 2 with $\mathbf{(2)}$ $||\mathrm{proj}_{\bar{S}}(\bar{K})||\sim1$, and $\mathbf{(3)}$ $\det(\mathcal{L}_S)\sim p$.
\end{thm}
\begin{proof}
To show $\mathbf{(1)}$ we assume otherwise, that there exists some $q\in\mathbb{Q}$ such that $\bar{S}=q\bar{K}$ and so $S_j=q\bar{K}_j$ for $1\leq j\leq 6$. But fixing $q=S_1/K_1$, this one same $q$ must likewise and identically satisfy $q=\frac{S_j}{K_j}$ for $2\leq j\leq 6$, even though $S_j\stackrel{\$}{\leftarrow}\mathbb{I}_p$. 

However, as $r$ and $t$ have $\gcd(r,t)=1$ and the $S_j$ are chosen uniformly with no presumed divisibility relations, these $K_j$ will be redistributed randomly in $\mathbb{I}_{S_j}$. Though with $S_j\in\mathbb{I}_p$ this is extremely unlikely: we estimate this probability as $\mathcal{P}=\prod_{j=2}^6S_j^{-1}\sim p^{-5}$.

Now to show both $\mathbf{(2)}$ and $\mathbf{(3)}$, if we write $\bar{b}_1,\bar{b}_2$ as the Gram-Schmidt reduction of $\mathcal{B}_S$, then without loss of generality, $\bar{b}_1=\bar{S}$ and $\bar{b}_2=\bar{K}-\mathrm{proj}_{\bar{S}}(\bar{K})$. Yet, as $\bar{S}=\frac{t}{r}\bar{K}-\frac{1}{r}\bar{P}$ and given the orthogonal projection $\mathrm{proj}_{\bar{S}}(\bar{K})$ has the minimal Euclidean distance from $\bar{S}$ in $\mathcal{L}_S$, we know
\begin{align*}
||\bar{b}_2||=||\bar{K}-\mathrm{proj}_{\bar{S}}(\bar{K})||\leq||\bar{K}-(r/t)\bar{S}||=||(1/t)\bar{P}||.    
\end{align*}
Now, $||\bar{P}||\leq\sqrt{6}t$ so that $||(1/t)\bar{P}||\sim1$ and hence $||\bar{b}_2||\sim1$ which means $\bar{K}$ and $\bar{S}$ are nearly parallel. Hence, by the Gram-Schmidt basis form of lattice determinants, $\det(\mathcal{L}_S)=||\bar{b}_2||\cdot||\bar{b}_1||\sim1\cdot p\sim p$.
\end{proof}

\subsection{LRA Overview}\label{sec:overv}
We start by observing the LRA splits with almost complete independence over public polynomials $P^L$ and $P^R$. We emphasize all following operations are performed in parallel for both key-halves as we briefly outline the main steps of the LRA, with rigorous details coming later. 
\begin{enumerate}
    \item For each $\bar{P}=\bar{P}^L,\bar{P}^R\in\mathbb{Z}^6$ we construct $D\in\mathcal{M}(\mathbb{Z},5\times6)$ of rank 5 by assembling and row-reducing vectors built using the Bezout coefficients of pairs of public coefficients $(P_j,P_k)\in\mathbb{Z}^2$, $1\leq j<k\leq 6$ as computed by the extended Euclidean algorithm. We have named this object $D$ the discriminator matrix, where provably $D\bar{S}=t\bar{w}$ (and also $D\bar{K}=r\bar{w}$) for some $\bar{w}\in\mathbb{Z}^5$.
    \item Using lattice reduction we compute the row-equivalent $U=LLL(D)$, where now $U\bar{S}=(0,0,0,0,t)$ and $U\bar{K}=(0,0,0,0,r)$ so that $\bar{S},\bar{K}\in\ker(\{U_1,...,U_4\})$. As this kernel has echelon basis $\mathcal{B}_E=\{\bar{E}_1,\bar{E}_2\}$ such that $\mathcal{L}(\mathcal{B}_E)=\mathcal{L}_S$, we may trust $\bar{S}=c_1\bar{E}_1+c_2\bar{E}_2$ for some unknown $c_1,c_2\in\mathbb{Z}$. However, we avoid bruteforce searching for $\bar{S}$ directly within $\mathbb{Z}^6$ by instead (first) moving to operations over $\mathbb{F}_p$.
    \item Since the homomorphism $\pi$ splits over both scalar (integer) multiplication and vector addition, then $\bar{\Psi}=\pi(\bar{S})=\pi(c_1)\pi(\bar{E}_1)+\pi(c_2)\pi(\bar{E}_2)$. Hence, abstractly defining $\bar{\Theta}\in\mathbb{F}_p^6$ as $\bar{\Theta}=\Psi_1^{-1}\bar{\Psi}=[\Psi_1^{-1}\pi(c_1)]\pi(\bar{E}_1)+[\Psi_1^{-1}\pi(c_2)]\pi(\bar{E}_2)$, then $\bar{\Theta}$ is representable in terms of vectors we now possess, yet forcing $\Theta_1=1$ strongly narrows the search.
    \begin{enumerate}
        \item We actually find $\bar{\Theta}$ using that, by construction of HPPK, $0=\phi(\rho)=\Psi(\rho,1,\rho^3)=\Theta(\rho)$ for some specific $\rho\in\mathbb{F}_p$. Hence, for $\bar{\beta}=(1,\rho,\rho^2)$ we must have $0=({\Psi}_1,{\Psi}_2,{\Psi}_3)\bullet\bar{\beta}=({\Psi}_4,{\Psi}_5,{\Psi}_6)\bullet\bar{\beta}=({\Theta}_1,{\Theta}_2,{\Theta}_3)\bullet\bar{\beta}=({\Theta}_4,{\Theta}_5,{\Theta}_6)\bullet\bar{\beta}$. With this fact and the $\pi(\bar{E}_i)$ in our possession, we can compute a special quartic polynomial $\Gamma(x)\in\mathbb{F}_p[x]$ such that $\Gamma(\rho)=0$ also. Thus we obtain roots $\rho_j$, $1\leq j\leq 4$, each relating to a candidate $\bar{\Theta}_{\rho_j}$ for $\bar{\Theta}$. 
        \item Having both $\Gamma^L$ and $\Gamma^R$ allows us to compare among a maximum 16 candidate combinations for $\bar{\Theta}^L$ and $\bar{\Theta}^R$. We can determine the correct values since $\frac{\Theta^L(x)}{\Theta^R(x)}=\gamma\frac{\Psi^L(x,1,x^3)}{\Psi^R(x,1,x^3)}=\gamma\frac{\phi^L(x)}{\phi^R(x)}$ for some $\gamma\in\mathbb{F}_p$, where the likelihood of two random quintics over $\mathbb{F}_p$ dividing to a ratio of linear polynomials is negligible. For efficiency we use the polynomial Euclidean algorithm and check whether $\deg(\gcd(\Theta^L_{\rho_j},\Theta^R_{\rho_{j'}}))=4$.
    \end{enumerate}
    \item Now possessing both correct $\bar{\Theta}$ we expect $\bar{\Theta}\neq\bar{\Psi}$ as we chose $\Theta_1=1$ to simplify finding it. Intending to complete $\bar{\Psi}$, we use several steps to move from $\bar{\Theta}\in\mathbb{F}_p^6$ to $\bar{S}=I(\bar{\Psi})\in\mathcal{L}_S\cap\mathbb{I}_p^6\subset\mathbb{Z}^6$, with every following operation giving an essentially deterministic output. 
    \begin{enumerate}
        \item For $1\leq j\leq 5$, draw $\epsilon_j\stackrel{\$}{\leftarrow}\mathbb{F}_p$ and let $\bar{X}_{\epsilon_j}=I(\epsilon_j\bar{\Theta})\in\mathbb{Z}^6$. We yet expect $\bar{X}_{\epsilon_j}\notin\mathcal{L}_S$ as the multiplications of ``$\epsilon_j\bar{\Theta}$'' are done over $\mathbb{F}_p$ while $I$ is a mere injection, not a homomorphism. 
        \item We then define $\bar{Y}=m_1\bar{X}_{\epsilon_1}+\cdots+m_5\bar{X}_{\epsilon_5}=d_{1}\bar{E}_{1}+d_{2}\bar{E}_2\in\mathcal{L}_S$ for some $m_{j},d_{i}\in\mathbb{Z}$, using the fact that any seven vectors over $\mathbb{Z}^6$ must be linearly dependent. Indexing $\bar{Y}$, we execute this process 6 times to obtain $\bar{Y}_1,...,\bar{Y}_6$. Even though $\bar{Y}_k\in\mathcal{L}_S$ we expect $\bar{Y}_k\notin\mathbb{I}_p^6$ as the $\bar{Y}_k$ coefficients are typically too large or alternate signs.
        \item Hence computing $\{\bar{Z}_1,\bar{Z}_2\}=LLL(\{\bar{Y}_1,...,\bar{Y}_6\})\subset\mathcal{L}_S$, we retrieve two linearly independent lattice vectors, but now with $||\bar{Z}_i||\sim p$. The foregoing conditions have also guaranteed that $\bar{Z}_i\equiv a_i\bar{S}\bmod p$ for some $a_i\in\mathbb{I}_p$. We define the set of possible secret vectors as $\mathcal{Z}=\{q_1\bar{Z}_1+q_2\bar{Z}_2:q_i=\frac{n_i}{d}\in\mathbb{Q}, |n_i|,|d|\leq 4\log\log p\}$; our exacting process will entail $\bar{S}\in\mathcal{Z}$. 
    \end{enumerate}
    \item After guessing some particular $\bar{S}'\in \mathcal{Z}$, we recover its related $t'$ via the formula ``$U_5\bullet\bar{S}=t$'', then use simple modular arithmetic to find $r'$. We can verify all three elements using the public key equation ``$\bar{P}=r\bar{S}\bmod t$'', iterating through all of $\mathcal{Z}$ until this equation is indeed satisfied.
    Secret keys that relate equivalently to the public key, which frequently exist, are considered acceptable.
\end{enumerate}
Following upon this broad picture we present a toy example, afterwards moving into a more thoroughgoing discussion of the logic and reasoning of the LRA.

\subsection{LRA Toy Example}\label{sec:toy}
We now give a toy example of the LRA versus HPPK. Let $p=97$ be our base parameter, a 7-bit prime, where we use such a small size only for readability. Consider the public key $pk=(\bar{P}^L,\bar{P}^R)$ with
\begin{align*}
\bar{P}^L&=(2337747, 4614975, 3815553, 3783181, 3383470, 4861276),\\
\bar{P}^R&=(3645006, 7898767, 2132928, 1110273, 6060407, 7572485),
\end{align*}
computed from the secret key $sk=(\bar{\Psi}^L,r^L,t^L,\bar{\Psi}^R,r^R,t^R)$ with
\begin{align*}
\bar{\Psi}^L&=(47, 39, 5, 91, 74, 32),\hspace{2mm} r^L=4954167,\hspace{2mm} t^L=6985094;\\
\bar{\Psi}^R&=(46, 9, 80, 87, 61, 27),\hspace{2mm} r^R=4460711,\hspace{2mm} t^R=8061908.
\end{align*}

We show the major computations for $\bar{P}^L$, largely suppressing the superscript $L$, and only stating parallel results for $\bar{P}^R$ as they become relevant.

Having computed the discriminator matrix $D=D^L$ as
\begin{equation*}
D=\left[\begin{matrix}
1&0&0&0&1485388& -1033838\\
0&1&0&1&135034 &-93986\\
0&0&1&1& 1485389 &-1033839\\
0&0&0&2&1080281 & -751882\\
0&0&0&0&2430638& -1691735\\
\end{matrix}\right]    
\end{equation*}
lattice reduction gives
\begin{equation*}
LLL(D)=\left[\begin{matrix}
-1&0&  1    &  0    &  1    & -1\\
0&1&-1   &  -2   &   2   &   0\\
-2&-1&   -1  &    0  &    1  &    2\\
-3&3&-2 &     2 &    -2 &     0\\
22310& -16851& -44774&  53017&  39054& -28030\\
\end{matrix}\right].    
\end{equation*}
As $U=LLL(D)$ we keep $U_5=LLL(D)$ for later, and now standard nullspace computations determine $\ker(\{U_1,..,U_4\})$ is thus generated by 
\begin{equation*}
\left[\begin{matrix}
1& 15& 19& -2&  0& 18\\
0 &18& 24& -5& -2& 22\\
\end{matrix}\right]=(\bar{E}_1,\bar{E}_2)^T.    
\end{equation*}
Next we move our computational frame from $\mathbb{Z}$ to $\mathbb{F}_p$, obtaining the projected and normalized vectors in $\mathbb{F}_p^6$ as
\begin{align*}
\bar{\tau}&=\pi(1)^{-1}\pi(\bar{E}_1)=(1, 15, 19, 95, 0, 18),\\
\bar{\alpha}&=\pi(18)^{-1}\pi(\bar{E}_2)=(0, 1, 66, 59, 43, 12).
\end{align*}
Now substituting coefficient values into formula (4) for $\Gamma(x)$ we get 
\begin{align*}
\Gamma&=(x+66z^2)(95+0z+18z^2)-(1+15z+19z^2)(59+43z +12z^2),\\
&=87(x + 70)(x + 74)(x^2 + 80z + 78).
\end{align*}
With the above factorization we have $r_1=p-70=27$ and $r_2=p-74=23$ as potential values for $r$.
Following up on $r_1$ we get 
\begin{equation*}
\mu_1=-(1+15\cdot27+19\cdot27^2)(27+66\cdot27^2)^{-1}=77,    
\end{equation*}
with similar computations showing $\mu_2=56$ for $r_2$ so that
\begin{align*}
\bar{\Theta}_{1}^L&=\bar{\tau}+77\bar{\alpha}=(1, 92, 57, 79, 13, 69),\\
\bar{\Theta}_{2}^L&=\bar{\tau}+56\bar{\alpha}=(1, 71, 29, 4, 80, 11).
\end{align*}
Whereas we also obtain 
\begin{align*}
\bar{\Theta}_{1}^R&=(1, 90, 58, 55, 90, 33),\\
\bar{\Theta}_{2}^R&=(1, 74, 65, 4, 92, 28)
\end{align*}
and yet
\begin{align*}
\gcd(\bar{\Theta}_1^L,\bar{\Theta}_1^R)&=\gcd(\bar{\Theta}_1^L,\bar{\Theta}_2^R)=\gcd(\bar{\Theta}_2^L,\bar{\Theta}_1^R)=1,\\
\gcd(\bar{\Theta}_2^L,\bar{\Theta}_2^R)&=23+82z +92z^3+x^4
\end{align*}
so we know $\bar{\Theta}^L=\bar{\Theta}_2^L$ and $\bar{\Theta}^R=\bar{\Theta}_2^R$ are the true scaled vectors of $\bar{\Psi}^L$ and $\bar{\Psi}^R$, respectively. Continuing the ``$L$'' case while dropping this superscript, we generate $\epsilon_j\in\{93, 73, 40, 54, 34\}\subset\mathbb{F}_p$ giving, for example, 
\begin{equation*}
\bar{X}_{93}=I(93\cdot(1, 71, 29, 4, 80, 11))=(93, 7, 78, 81, 68, 53)
\in\mathbb{Z}^6    
\end{equation*} and eventually
\begin{align*}
74\bar{E}_1-50\bar{E}_2+\bar{X}_{93}-\bar{X}_{73}-2\bar{X}_{40}+\bar{X}_{54}-2\bar{X}_{34}=\bar{0}    
\end{align*}
so that $\bar{Y}_1=74\bar{E}_1-50\bar{E}_2=
(74, 210,206,102,100,232)\in\mathcal{L}_S$. Yet $Y_{12}=210>97=p$ so that $\bar{Y}_1\notin\mathbb{I}_p^6$. Obtaining the 5 other $\bar{Y}_k$'s we compose our matrix 
\begin{equation*}
M_{\mathcal{Y}}=\left[\begin{matrix}
74& 210 &206&102 &100& 232\\
52  & 6& -44& 111 & 86 &-10\\
84 &144 &108 &142& 124 &148\\
131& 183 &113& 233& 198& 180\\
 5& -33& -49&  20&  12& -42\\
84& 144& 108& 142& 124& 148\\
\end{matrix}\right].    
\end{equation*}
Then for $LLL(M_{\mathcal{Y}})$ we have only two nonzero rows, being
\begin{align*}
\bar{Z}_1&=(5,-33,-49,20,12,-42),\\
\bar{Z}_2&=(47,39,5,91,74,32)
\end{align*}
where we observe that $\bar{Z}_2$ and $\bar{Z}_1-\bar{Z}_2=(42, 72, 54, 71, 62, 74)$ are the only linear combinations in $\mathbb{I}_p^6$, everything else having too large of positive coefficients, or negatives. 

Trying $\bar{S}'=\bar{Z}_1-\bar{Z}_2$ first we get $U_5\bullet\bar{S}'=1417287=t'$ and $\gcd(t',S'_4)=1=-19\cdot1417287+379274\cdot71$ and so ${S'}_4^{-1}\bmod t'=379274$ and $r'=379274\cdot3783181\bmod t'=831794$ and finally 
\begin{equation*}
r'\bar{S}'\bmod t'=(920460, 363114, 980979, 948607, 548896, 609415)\neq\bar{P}    
\end{equation*}
so that this $\bar{S}'$ fails and we try the next. We might also have merely observed that $t'<P_i$ for every $i$, which is actually impossible for the true $t$, but our test is more general. However, using $\bar{S}'=\bar{Z}_2=\bar{S}^L$, returns $r^L$ and $t^L$ correctly, passing the necessary test of comparison with $\bar{P}^L$. Similar computations with $\bar{\Theta}^R$ return
\begin{align*}
\bar{Z}_1&= (13 , 89 ,-28 ,-45 , 32 , 73),\\   
\bar{Z}_2&=(46 ,9 , 80,  87,  61,  27),
\end{align*}
for which only $\bar{Z}_2\in\mathbb{I}_p^6$ as a linear combination. Analogous computations show indeed $\bar{S}^R=\bar{Z}_2$ while recovering $r^R$ and $t^R$. Subsequent test ciphertexts can be decrypted as necessary.

\section{The Lattice Reconstitution Attack: In-Depth Investigations}\label{sec:LRA-depth}
We now move into our thorougoing explorations of the LRA, while giving algorithmic descriptions for its components along with formal proofs of their efficacy.
\subsection{The Discriminator Matrix and LLL Reduction}\label{sec:discrim}
This section comprises both points 1 and 2 from the overview in Section~\ref{sec:overv}. 

Entering into the details of our discriminator matrix construction, we show how to decisively obtain further information on the otherwise concealed $\mathcal{L}_S$ via one of its elements, the public vector $\bar{P}$.

Define $g_{ij}=\gcd(P_i,P_j)=a_{ij}P_{i}+b
_{ij}P_{j}$, for $1\leq i<j\leq6$ with $a_{ij},b_{ij}\in\mathbb{Z}$ as the Bezout constants given by the extended Euclidean algorithm. Assembling the set $\mathcal{G}=\{(g_{ij},a_{ij},b_{ij}):1\leq i<j\leq 6\}$, note $|\mathcal{G}|=\binom{6}{2}=15$ and that we can take any two distinct $g_{ij},g_{k\ell}$ to find case-specific numbers $c_{1},c_2\in\mathbb{N}$, such that $c_1g_{ij}=\mathrm{lcm}(g_{ij},g_{k\ell})=c_2g_{k\ell}$. Furthermore,
\begin{align}
c_1g_{ij}&=c_2g_{k\ell}\nonumber\\
c_1(a_{ij}P_{i}+b_{ij}P_{j})&=c_2(a_{k\ell}P_{k}+b_{k\ell}P_{\ell})\label{eq:rearr}\\
a'_{ij}P_{i}+b'_{ij}P_{j}&=a'_{k\ell}P_{k}+b'_{k\ell}P_{\ell}\nonumber\\
a'_{ij}(rS_{i}-tK_{i})+b'_{ij}(rS_{j}-tK_{j})&=a'_{k\ell}(rS_{k}-tK_{k})+b'_{k\ell}(rS_{\ell}-tK_{\ell})\nonumber\\
r(a'_{ij}S_{i}+b'_{ij}S_{j}-a'_{k\ell}S_{k}-b'_{k\ell}S_{\ell})&=t(a'_{ij}K_{i}+b'_{ij}K_{j}-a'_{k\ell}K_{k}-b'_{k\ell}K_{\ell}).\label{eq:Rt}
\end{align}
Padding with necessary zeros for missing variables, the above relation specifies a vector $\bar{n}_{(ij,k\ell)}\in\mathbb{Z}^6$ with dot product equation
\begin{equation}\label{ortho}
r(\bar{n}_{(ij,k\ell)}\bullet \bar{S})=t(\bar{n}_{(ij,k\ell)}\bullet\bar{K}).
\end{equation}
Observing $\gcd(t,r)=1$, we know $t$ must wholly divide the left-hand dot product giving the peculiar property that $\bar{n}_{(ij,k\ell)}\bullet\bar{S}=tc$\label{tdivvy} for some $c\in\mathbb{Z}$. Evidently, for $a,b\in\mathbb{Z}$, 
\begin{align*}
\left[a\bar{n}_{(i'j',k'\ell')}+b\bar{n}_{(ij,k\ell)}\right]\bullet\bar{S}&=a\bar{n}_{(i'j',k'\ell')}\bullet\bar{S}+b\bar{n}_{(ij,k\ell)}\bullet\bar{S}\\
&=atc'+tbc\\
&=t(ac'+bc)    
\end{align*}
so this property is linear.

Defining the total set of such vectors as $\mathcal{N}=\{\bar{n}_{(ij,k\ell)}:1\leq i<j\leq6,1\leq k<\ell\leq 6,i<k\}$, for any $\bar{n}\in\mathcal{N}$ we cannot expect $\bar{n}\bullet\bar{S}=t0=0$ though it is yet possible for $\bar{u}\in\mathcal{L}(\mathcal{N})$ that some fortuitous linear combinations allows $\bar{u}\bullet\bar{S}=0$. In which case, via Equation~\eqref{ortho}, we obtain $\bar{u}\bullet\bar{K}=0$ as well. Hence, if we can somehow find $\bar{u}_1,...,\bar{u}_4\in\mathcal{L}(\mathcal{N})$ as linearly independent and orthogonal to $\bar{S}$ and $\bar{K}$, thus assembled as the rows of $U'\in\mathcal{M}(\mathbb{Z},4\times6)$, then $\ker(U')=\{m_1\bar{S}+m_2\bar{K}: m_1,m_2\in\mathbb{Z}\}=\mathcal{L}_S$. From which point, we can efficiently obtain our echelon basis $\mathcal{B}_E=\{\bar{E}_1,\bar{E}_2\}$ via the standard computation of $\ker(U')$ and trust that $\bar{S}=m'_1\bar{E}_1+m'_2\bar{E}_2$ for some $m'_1,m'_2\in\mathbb{Z}$. 

However, the trick as attackers is to efficiently find this $U'$ without prior knowledge of $\bar{S}$ or $\bar{K}$. Though indeed, norm reduction alone can force the required orthogonalities as needed for the LRA, with an effective theoretical bound given below.

\begin{lem}\label{lem:normortho}
\textbf{(Norm-Orthogonality)} For $\bar{u}\in\mathcal{L}(\mathcal{N})$, if $||\bar{S}||\cdot||\bar{u}||<t$ then $\bar{u}$ is orthogonal to both $\bar{S}$ and $\bar{K}$.
\end{lem}
\begin{proof}
Beginning with $\bar{u}\in\mathcal{L}(\mathcal{N})$, by Cauchy-Schwarz and our condition on discriminator vectors, $|ct|=|\bar{S}\bullet\bar{u}|<||\bar{S}||\cdot||\bar{u}||<t$ and so $|c|<\frac{t}{t}=1$. As $c\in\mathbb{Z}$ this forces $c=0$. \end{proof}

This is the intended purpose of our discriminator matrix construction, we thus aim to achieve this norm-orthogonality for $D\subset\mathcal{L}(\mathcal{N})$ via lattice reduction. As will be proven in Theorem~\ref{thm:discrimLLL}, for $U=LLL(D)$ we get $U_j\bullet\bar{S}=0$ for $1\leq j\leq 4$. (Convenient for later use in the LRA, we also obtain $U_5\bullet\bar{S}=t$.) 

Let $\mathbf{echelonform}(X)$ be the simple process that reduces any finite $X\subset\mathbb{Z}^6$ to a maximum rank matrix in integer echelon form (having dropped all zero rows). 
Formally defining the discriminator matrix as $D=\mathbf{echelonform}(\mathcal{N})$, to elucidate its properties we approach its base set $\mathcal{N}$, first computing $|\mathcal{N}|$. We note that Equation~\eqref{eq:Rt} gives a nontrivial relation among the coefficients of $\bar{P}$ whenever any pair $(i,j)\neq(k,\ell)$. Since also $\bar{n}_{(ij,k\ell)}=-\bar{n}_{(k\ell,ij)}$ we know that apart from superfluous reflections by $-1$, merely considered as a set, $|\mathcal{N}|=\frac{1}{2}|\mathcal{G}|\left(|\mathcal{G}|-1\right)=105$, though we need the following lemma for upcoming arguments on linear basis representation.
\begin{lem}\label{lem:rank5}
\textbf{(Sufficient Rank of $\mathcal{N}$)} With overwhelming probability, $\mathcal{N}$ as a linear system over $\mathbb{Q}$ has rank 5. 
\end{lem}
\begin{proof}
Begin by noting the coarsely labeled constants $c_1,c_2$ from Equation~\eqref{eq:rearr} often differ between cases of $i,j,k$ and $\ell$. These constants, while symbolically suppressed within this lemma, are considered within the scope of our ``$\sim$'' notation. 

Observe that $\mathcal{N}\subset\mathbb{Z}^6$ is at most rank 5 over $\mathbb{Q}$ because, from a simple rearrangement of Equation~\eqref{eq:rearr}, we nontrivially have $\bar{n}_{(ij,k\ell)}\bullet \bar{P}=0$. 

We now define a matrix $M\in\mathcal{M}(\mathbb{Z},5\times6)$ with rows drawn from $\mathcal{N}$, showing it is effectively always rank 5; certainly the entire system $\mathcal{N}$ is not less. Hence, letting
\begin{align*}
M&=\left[\begin{matrix}
a_{12}-a_{16}&b_{12}&0&0&0&-b_{16}\\
a_{12}-a_{15}&b_{12}&0&0&-b_{15}&0\\
a_{12}-a_{14}&b_{12}&0&-b_{14}&0&0\\
a_{12}-a_{13}&b_{12}&-b_{13}&0&0&0\\
a_{13}&-a_{23}&b_{13}-b_{23}&0&0&0\\
\end{matrix}\right],
\end{align*}
given that $M_1,M_2,M_3$ have a uniquely placed nonzero coefficient they cannot involve in any linear dependence relations within $M$. The only possible dependency is thus if $M_4=qM_5$ for some $q\in\mathbb{Q}$. Hence $a_{12}-a_{13}=qa_{13}$ and $-b_{13}=q(b_{13}-b_{23})$ so that
\begin{align*}
&\frac{a_{12}-a_{13}}{a_{13}}=q=\frac{-b_{13}}{b_{13}-b_{23}}
\end{align*}
which implies
\begin{align}
(a_{12}-a_{13})(b_{13}-b_{23})=-a_{13}b_{13},\label{eq:noPdiv}
\end{align}
though the right-hand side of Equation~\eqref{eq:noPdiv} has no dependence on $P_2$, whereas the left does. Moreover, any satisfaction of Equation~\eqref{eq:noPdiv} is thus incidental and of negligible likelihood, of probability $\mathcal{P}\sim p^{-4}$ given Lemma~\ref{lem:heuristiclem1}. 
\end{proof}

We now prove our key theorem showing how the discriminator matrix reveals critical information on the secret lattice $\mathcal{L}_S$. While comparable to the unproven Heuristic 6 of~\cite{phongorthog}, we indeed present a formal proof for our given context.
\begin{thm}\label{thm:discrimLLL}
\textbf{(Discriminator Matrix and LLL Reduction)}

Let $U=LLL(D)\in\mathcal{M}(\mathbb{Z},5\times6)$ and assume the Gaussian Heuristic holds for $\mathcal{L}(D)$. If $2||\bar{S}||^{\frac{5}{4}}<t$, then both $\ker(\{U_1,...,U_4\})=\mathcal{L}_S$ and $U_5\bullet\bar{S}=t$ with overwhelming probability.
\end{thm}
\begin{proof}
 As evidently $\ker(D)=\ker(\mathcal{N})=\mathcal{L}(\bar{P})$, from~\cite{mcmullenlattice} we know $\det(\mathcal{L}(D))=||\bar{P}||$. Also expecting $||P||<t$, so with LLL parameter $\delta=\frac{3}{4}$, the typical norm reduction conditions given in~\cite{LLL}, along with $\mathcal{N}$ being rank 5 (see Lemma~\ref{lem:rank5}), we obtain 5 vectors $U_j$ such that
\begin{align*}
\prod_{j=1}^5||U_j||\leq2^5\det(\mathcal{L}(D))=2^5||\bar{P}||<2^5t.
\end{align*}
We aim for a contradiction by assuming we have two non-orthogonal norms of $||U_4||,||U_5||\geq t\cdot||\bar{S}||^{-1}$ (see Lemma~\ref{lem:normortho}), so that
\begin{align}\label{eq:3normprod}
\prod_{j=1}^3||U_j||\leq\frac{2^{5}t}{(t\cdot||\bar{S}||^{-1})^2}=\frac{2^{5}||\bar{S}||^2}{t}.
\end{align}

Invoking the Gaussian Heuristic for $\mathcal{L}(D)$, we have the Euclidean norm of the shortest vector, denoted $\lambda_D$, is as $\lambda_D\sim t^{\frac{1}{5}}\leq ||U_i||$ for $1\leq i\leq 3$. After substitution of the latter inequality, with rearrangement and reduction, Equation~\eqref{eq:3normprod} then gives $t<2||\bar{S}||^\frac{5}{4}$, contradicting our theorem's assumption on $||\bar{S}||$.

Given the minimality of $U_5$ after LLL reduction we are assured that $U_5\bullet\bar{S}=t$; essentially the values for $c$ from $U_5\bullet\bar{S}=ct$ must be minimal but nonzero.
\end{proof}

For completeness we state $U_5\bullet\bar{K}=r$, though make no explicit use of the fact. 

Let $\mathbf{xgcdvec}(j,k,m,n):\{1,...,6\}^2\times\mathbb{Z}^2\rightarrow\mathbb{Z}^7$ be any efficient implementation of the extended Euclidean algorithm returning $(g,\bar{v})$ with $g=\gcd(m,n)=am+bn\in\mathbb{Z}$ and $\bar{v}\in\mathbb{Z}^6$ such that $v_j=a,v_k=b$ and 0, otherwise. We show the content of Theorem~\ref{thm:discrimLLL} in algorithmic form as Algorithm~\ref{dmr}, denoted $\mathcal{A}_{DMR}$.

\begin{algorithm}[h]\label{dmr}
\SetKwInOut{Input}{input}\SetKwInOut{Output}{output}
\caption{$\mathcal{A}_{DMR}$, Discriminator Matrix Reduction}
\Input{HPPK public half-key $\bar{P}\in\mathbb{Z}^6$}
\Output{Scaling vector $U_5\in\mathbb{Z}^6$ and echelon basis $\mathcal{B}_E$ for $\mathcal{L}_S$}
 $\mathcal{G}=\mathcal{N}=\emptyset$\;
    \For{$j,k\in\{1,...,6\}$ with $j<k$}{$\mathcal{G}=\mathcal{G}\cup\{\mathbf{xgcdvec}(j,k,P_j,P_k)\}$\;}
    \For{$(g_1,\bar{v}_1),(g_2,\bar{v}_2)\in \mathcal{G}$}{
    $\bar{n}=g_1\bar{v}_2-g_2\bar{v}_1$\;
    $\mathcal{N}=\mathcal{N}\cup\{\bar{n}\}$\;}  
    $D=\mathbf{echelonform}(\mathcal{N})$\;
    $U=LLL(D)$\;
    $\mathcal{B}_E=\ker(\{U_1,...,U_4\})$\;
    \Return{$(U_5,\mathcal{B}_E)$\;}
\end{algorithm}

Though indeed, given numerous equivalent bases for $\mathcal{L}_S$ lacking further information we cannot reliably recover $\mathcal{B}_S$ itself but only the minimal integer echelon form $\mathcal{B}_E=\{\bar{E}_1,\bar{E}_2\}$. Several more significant steps are required to determine $\bar{S}$, as we subsequently show.
\subsection{Moving Operations to $\mathbb{F}_p$}
This section relates to point 3 from the overview in Section~\ref{sec:overv}.

As attackers we know that even with only $\mathcal{B}_E$, as $\mathcal{L}(\mathcal{B}_E)=\mathcal{L}_S$ then still $\bar{S}=c_1\bar{E}_2+c_2\bar{E}_2$ for some $c_1,c_2\in\mathbb{Z}$, though there is the challenge of deciding precisely which $c_1,c_2$ will work with only the weak criteria that $S_i\in\mathbb{I}_p$. We now rather consider $\bar{\Theta}=\pi(S_1)^{-1}\pi(\bar{S})=\Psi_1^{-1}\bar{\Psi}\in\mathbb{F}_p^6$, with necessarily $\bar{\Theta}_1=1$, which can be found uniquely and efficiently. This process is the substance of the following two lemmas.
\begin{lem}\label{lem:thet}
\textbf{(Using Echelon Secret Basis for $\mathcal{L}_S$)} With $\mathcal{B}_E$ we can compute $\mathcal{T}\subset\mathbb{F}_p^6$ such that $|\mathcal{T}|\leq4$ and $\bar{\Theta}\in\mathcal{T}$.
\end{lem}
\begin{proof}
By construction of HPPK, there always exists some $\rho\in\mathbb{F}_p$ such that $\phi(\rho)=0$ and so 
\begin{align*}
\Psi(\rho,1,\rho^3)&=(\Psi_1+\Psi_2\rho+\Psi_3\rho^2)\cdot1+(\Psi_4+\Psi_5\rho+\Psi_6\rho^2)\cdot\rho^3\\
&=[\phi(\rho)\hat{\delta}_1(\rho)]\cdot1+[\phi(\rho)\hat{\delta}_2(\rho)]\cdot\rho^3=0+0=0.
\end{align*}

Thus define two vectors in $\mathbb{F}_p^6$ by $\bar{\tau}=\pi(e_{11})^{-1}\pi(\bar{E}_{1})$ and $\bar{\alpha}=\pi(e_{22})^{-1}\pi(\bar{E}_{2})$ for $1\leq j \leq 6$, these are simply the $\mathbb{F}_p$ forms of $\bar{E}_1,\bar{E}_2\in\mathbb{Z}^6$ with pivot coefficients equal to 1. They must indeed be linearly independent over $\mathbb{F}_p$ as $\tau_1=1\neq0=\alpha_1$. We observe that $\bar{\Theta}\in \mathrm{span}_{\mathbb{F}_p}(\bar{\tau},\bar{\alpha})$, being a mere scaling of $\bar{\Psi}$ for which certainly
\begin{equation*}
\bar{\Psi}=\pi(c_1\bar{E}_1+c_2\bar{E}_2)=\pi(c_1)\pi(\bar{E}_1)+\pi(c_2)\pi(\bar{E}_2)\in\mathrm{span}_{\mathbb{F}_p}(\bar{\tau},\bar{\alpha}).    
\end{equation*}
Furthermore, $\bar{\Theta}=\bar{\tau}+\mu\bar{\alpha}$ for some unique $\mu\in\mathbb{F}_p$, since $\Theta_1=\tau_1=1$ and $\alpha_1=0$ by construction. Since $\phi(\rho)=0$, let $\bar{\beta}=(1,\rho,\rho^2)$ and write
\begin{align*}
(\Psi_1,\Psi_2,\Psi_3)\bullet\bar{\beta}&=(1,\Theta_2,\Theta_3)\bullet\bar{\beta}=0\\
(\Psi_4,\Psi_5,\Psi_6)\bullet\bar{\beta}&=(\Theta_4,\Theta_5,\Theta_6)\bullet\bar{\beta}=0,
\end{align*}
which is equivalent to
\begin{align*}
\left[\begin{matrix}
1&\Theta_2&\Theta_3\\
\Theta_4&\Theta_5&\Theta_6\\
\end{matrix}\right]
\bar{\beta}=\bar{0}.
\end{align*}
Hence defining matrices $T,A\in\mathcal{M}(\mathbb{F}_p,2\times3)$ by 
\begin{equation*}
T=\left[\begin{matrix}
1&\tau_{2}&\tau_{3}\\
\tau_{4}&\tau_{5}&\tau_{6}\\
\end{matrix}\right],
A=\left[\begin{matrix}
0&1&\alpha_{3}\\
\alpha_{4}&\alpha_{5}&\alpha_{6}\\
\end{matrix}\right],
\end{equation*}
we obtain the total matrix equation $(T+\mu A)\bar{\beta}=\bar{0}$ equivalent to $\Theta(\rho)=0$. The root $\rho$ can be found first, followed by the quick recovery of $\mu$ and then $\bar{\Theta}$ itself. To see how, we note that our total matrix equation gives both
\begin{align}
&1+\tau_{2}\rho+\tau_{3}\rho^2+\mu\rho+\mu \alpha_{3}\rho^2=0,\label{firstrho}\\
&\tau_{4}+\tau_{5}\rho+\tau_{6}\rho^2+\mu \alpha_{4}+\mu \alpha_{5}\rho+\mu \alpha_{6}\rho^2=0.\label{2ndrho}
\end{align}
From~\eqref{firstrho} we obtain 
\begin{equation}\label{murho}
\mu=-(1+\tau_{2}\rho+\tau_{3}\rho^2)(\rho+\alpha_{3}\rho^2)^{-1}=-\psi_1(\rho)\cdot\psi_2(\rho)^{-1}\in\mathbb{F}_p,    
\end{equation}
having defined two polynomials $\psi_1(x)=1+\tau_{2}x+\tau_{3}x^2$ and $\psi_2(x)=x+\alpha_{3}x^2$. This polynomial evaluation equation for $\mu$ is valid since $\rho\neq0$ and $\rho\neq-\alpha_{3}$ with overwhelming likelihood, so that we avoid multiplication by a noninvertible element. Resubstituting~\eqref{murho} into~\eqref{2ndrho} and rearranging we get
\begin{align*}
&\psi_2(\rho)(\tau_{4}+\tau_{5}\rho+\tau_{6}\rho^2)-\psi_1(\rho)(\alpha_{4}-\alpha_{5}\rho-\alpha_{6}\rho^2)=0.
\end{align*}
Replacing the element $\rho$ by the variable $x$, defines a univariate quartic over $\mathbb{F}_p$,
\begin{equation}
\Gamma(x)=(x+\alpha_{3}x^2)(\tau_{4}+\tau_{5}x+\tau_{6}x^2)-(1+\tau_{2}x+\tau_{3}x^2)(\alpha_{4}-\alpha_{5}x-\alpha_{6}x^2) 
\end{equation}
that must have $\rho$ among at most 4 roots. Thus, after computing $\Gamma(x)$ uniquely from our previously acquired $\bar{\tau}$ and $\bar{\alpha}$, a simple factoring algorithm is the next step. 

Moreover, observe $\Gamma(x)$ is almost never identically 0, given its nonzero root $\rho$, but also its constant term of $-1\cdot\alpha_{4}=-\alpha_{4}$, which is randomly drawn from a huge range so overwhelmingly nonzero. Hence, we may always expect $\Gamma$ to function as needed within the bounds of the LRA. 

Computing and factorizing $\Gamma$, for any root $\rho'$ we can indeed determine some $\mu'$ by back substitution into formula~\eqref{murho}, obtaining $\bar{\Theta}'=\bar{\tau}+\mu'\bar{\alpha}$ as a candidate for $\bar{\Theta}$. The set of these candidates composes $\mathcal{T}$. 
\end{proof}

To describe Algorithm~\ref{athp} which implements Lemma~\ref{lem:thet} and finds candidates for $\Theta$, hence denoted $\mathcal{A}_{FC\Theta}$, let $roots(f)$ be any efficient algorithm to return all the roots of $f\in\mathbb{F}_p[x]$.

\begin{algorithm}[h]\label{athp}
\SetKwInOut{Input}{input}\SetKwInOut{Output}{output}
\caption{$\mathcal{A}_{FC\bar{\Theta}}$, Finding Candidates for $\bar{\Theta}$}
\Input{Echelon form basis $\mathcal{B}_E$ for $\mathcal{L}_S\subset\mathbb{Z}^6$}
\Output{$\mathcal{T}\subset\mathbb{Z}^6$ of candidates for $\bar{\Theta}$ with $|\mathcal{T}|\leq4$}
 $\bar{\tau}=\pi(E_{11})^{-1}\pi(\bar{E}_1)$\;
    $\bar{\alpha}=\pi(E_{22})^{-1}\pi(\bar{E}_2)$\;
    $\Gamma(x)=(x+\alpha_{3}x^2)(\tau_{4}+\tau_{5}x+\tau_{6}x^2)$
    
    \hspace{10mm}$-(1+\tau_{2}x+\tau_{3}x^2)(\alpha_{4}-\alpha_{5}x-\alpha_{6}x^2)$\;
    \For{$\rho'\in roots(\Gamma)$}{
       $\mu=-(1+\tau_{2}\rho'+\tau_{3}\rho'^2)(\rho'+\alpha_{3}\rho'^2)^{-1}$\;
       $\bar{\Theta}_{\rho'}=\bar{\tau}+\mu\bar{\alpha}$\;
       $\mathcal{T}=\mathcal{T}\cup\{\bar{\Theta}_{\rho'}\}$\; 
        }
        \Return{$\mathcal{T}$\;}
\end{algorithm}

We next consider the sets $\mathcal{T}^L$ and $\mathcal{T}^R$ together, assuming we have used both public half-keys, thus showing how to recover the true $\bar{\Theta}^L$ and $\bar{\Theta}^R$ from these candidate sets.
\begin{lem}\label{lem:trutheta}
\textbf{(Determining True $\bar{\Theta}$'s)} Having $\mathcal{T}^L$ and $\mathcal{T}^R$ we can find $\bar{\Theta}^L$ and $\bar{\Theta}^R$ with overwhelming probability.  
\end{lem}
\begin{proof}
According to Lemma~\ref{lem:thet} we can execute all foregoing steps independently on either $\bar{P}^X$ to calculate all candidates $\bar{\Theta}'^X$. We may then use their polynomial forms and check which potential $\rho'^X$ values gives $\deg(\gcd(\Theta'^L(x),\Theta'^R(x)))\geq4$. 

From Theorem 5.1 in~\cite{danielsgcds} we know two random polynomials $f_1(x),f_2(x)\in\mathbb{F}_p[x]$ of degree 5 have a greatest common divisor of degree 4 with negligible probability $\mathcal{P}=p^{-4}(1-p^{-1})$. With no more than 16 possible comparisons we may expect only the true and necessarily present $\Theta^L(x)$ and $\Theta^R(x)$ to return this correct degree.        
\end{proof}

We likewise describe Algorithm~\ref{ftt}, denoted $\mathcal{A}_{FT\Theta}$ which implements the deterministic Lemma~\ref{lem:trutheta}, using the full public key to decide the correct $\bar{\Theta}^L,\bar{\Theta}^R$.

\begin{algorithm}[h]\label{ftt}
\SetKwInOut{Input}{input}\SetKwInOut{Output}{output}
\caption{$\mathcal{A}_{FT\bar{\Theta}}$, Finding the True $\bar{\Theta}$}
\Input{$\mathcal{T}^L,\mathcal{T}^R\subset\mathbb{Z}^6$}
\Output{$\bar{\Theta}^L,\bar{\Theta}^R\in\mathbb{Z}^6$}
 $\bar{\Xi}^L=\bar{\Xi}^R=\bar{0}$\;
 \For{$\bar{\Theta}^L_{\rho_1}\in\mathcal{T}^L,\bar{\Theta}_{\rho_2}^R\in\mathcal{T}^R$}{
        \If{ $\deg(\gcd(\Theta(x)_{\rho_1}^L,\Theta(x)_{\rho_2}^R))\geq4$}{
        $\bar{\Xi}^L=\bar{\Theta}_{\rho_1}^L$\;$\bar{\Xi}^R=\bar{\Theta}_{\rho_2}^R$\;
        }
        }
 \Return{$(\bar{\Xi}^L,\bar{\Xi}^R)$\;       
        }
\end{algorithm}
\subsection{Returning Operations to $\mathbb{Z}$}\label{sec:opsFp}
Once again suppressing the ``$L,R,X$'' superscripts, and now with the intention of recovering a small range of possibilities for the true $\bar{S}\in\mathbb{I}_p^6$ from $\bar{\Theta}\in\mathbb{F}_p^6$ and $\mathcal{B}_E$, we must be aware that, though assuredly $\bar{S}=I(\Psi_1\bar{\Theta})=I(\Psi_1)I(\bar{\Theta})\bmod p$, we expect $\bar{S}\neq I(\Psi_1)I(\bar{\Theta})$. The function $I$ is not a homomorphism, failing to preserve finite field operations and relations, so that typically even $I(\bar{\Theta})\notin\mathcal{L}_S$. To avoid merely guessing the uniformly selected $\pi(S_1)=\Psi_1\in\mathbb{F}_p$, instead preferring to efficiently and deterministically find $\bar{S}$, we proceed as in the following theorem.

\begin{thm}\label{thm:Zrec}
\textbf{(Final Secret Basis Theorem)} Using $\bar{\Theta}$ and $\mathcal{B}_E$ we can compute $\bar{Z}_1,\bar{Z}_2\in\mathcal{L}_S$ such that $\bar{S}\in\mathcal{Z}=\{q_1\bar{Z}_1+q_2\bar{Z}_2:q_i=\frac{n_i}{d}\in\mathbb{Q}; d,|n_i|\leq4\log\log p\}$ with probability $\mathcal{P}_{\bar{S}\in\mathcal{Z}}\geq0.93$ tending to 1 as $p\rightarrow\infty$.
\end{thm}
\begin{proof}
Our intention is to use $\bar{\Theta}\in\mathbb{F}_p^6$ along with $\mathcal{B}_E$ to generate progressively restricted subsets of $\mathbb{Z}^6$, at last always obtaining the requisite $\bar{Z}_1,\bar{Z}_2$.

We begin by defining $\bar{X}_\epsilon=I(\epsilon\bar{\Theta})\in\mathbb{Z}^6$ with $\epsilon\in\mathbb{F}_p$, yet expecting that $\bar{X}_\epsilon\notin\mathcal{L}_S$. Nevertheless, if we have $\bar{X}_{\epsilon_j}$ for $1\leq j\leq 5$ then alongside $\bar{E}_1,\bar{E}_2\in\mathbb{Z}^6$ with total of 7 vectors we have exceeded the maximum module dimension of 6. Hence, there exist constants $d_{1},d_{2},m_1,...,m_5\in\mathbb{Z}$ such that 
\begin{align*}
d_{1}\bar{E}_1+d_{2}\bar{E}_2+m_1\bar{X}_{\epsilon_1}+\cdots+m_5\bar{X}_{\epsilon_5}=\bar{0}  
\end{align*}
which is equivalent to
\begin{align*}
d_{1}\bar{E}_1+d_{2}\bar{E}_2&=-m_1\bar{X}_{\epsilon_1}-\cdots-m_5\bar{X}_{\epsilon_5}
\end{align*}
while still
\begin{align*}
d_{1}\bar{E}_1+d_{2}\bar{E}_2&\equiv-m_1I(\epsilon_1)I(\bar{\Theta})-\cdots-m_5I(\epsilon_5)I(\bar{\Theta})\bmod p\\
&\equiv-(m_1I(\epsilon_1)+\cdots+m_5I(\epsilon_5))I(\bar{\Theta})\bmod p\\
&\equiv k'\bar{S}\bmod p,
\end{align*}
for some $k'\in\mathbb{Z}$, unknown to the attacker. 

Thus, defining $\bar{Y}=d_{1}\bar{E}_1+d_{2}\bar{E}_2\in\mathbb{Z}^6$, we note that $\bar{Y}\neq\bar{0}$ as the $\bar{E}_i$ are linearly independent over $\mathbb{Q}$, as are the 5 randomly generated $\bar{X}_{\epsilon_j}$.

Indeed, since all of $\bar{S}$ is drawn at uniform random from $\mathbb{I}_p$, then so is $I(\Psi_1^{-1})$. Hence the final 5 coefficients of $\Psi_1^{-1}\bar{\Psi}=\bar{\Theta}$ will also be uniform random in $\mathbb{F}_p$. Now, we do observe that ``$\bar{X}_{\epsilon_j}=I(\epsilon_j)I(\bar{\Theta})\bmod p$'' directly forces linear dependence relations over $\mathbb{F}_p$ for any two $X_{\epsilon_j},X_{\epsilon_{j}'}$. However, since all five $\epsilon_j\stackrel{\$}{\leftarrow}\mathbb{F}_p$ are uniform draws, the modular reductions implicit in every $X_{\epsilon_j}\in\mathbb{Z}^6$ uniformly randomize their coefficients within $\mathbb{I}_p$. Moreover, as (scalar) multiplication operations over $\mathbb{Q}$ are noncommutative with those over $\mathbb{F}_p$, this implies linear independence over $\mathbb{Q}$ for all five $X_{\epsilon_j}$ with overwhelming probability.  

Hence, we now have $\bar{Y}\in\mathcal{L}_S$, while also $\bar{Y}\equiv k'\bar{S}\bmod p$, so in several respects formally close to $\bar{S}$. Yet, up to this point, we have made insufficient norm-restrictions so cannot assure the further requirement that $||\bar{Y}||\sim p$; experimentally we see rather that $||\bar{Y}||\sim p^2$. We thus attempt another size-reduction process, so index $\bar{Y}$ and assemble $\bar{Y}_k$ for $1\leq k\leq 6$ to construct $M_{\mathcal{Y}}\in\mathcal{M}(\mathbb{Z},6\times6)$ and then compute $LLL(M_{\mathcal{Y}})$. This LLL-reduction thus gives a smaller-normed two-dimensional basis for the maximal sublattice $\mathcal{L}_Z\subset\mathcal{L}_S$ with all vectors $\bar{v}\in\mathcal{L}_Z$ having $\bar{v}=a\bar{S}\bmod p$ for some $a\in\mathbb{I}_p$.

We use an often excessive $1\leq k\leq6$ to ensure that, with randomization, we always land within this maximal $\mathcal{L}_Z$, employing the LLL variant for linearly dependent sets~\cite{LLL-LD}. Given $\mathcal{L}_Z$ is of dimension 2, using the LLL algorithm is equivalent to the Gaussian/Lagrange lattice reduction algorithm on two-dimensional lattices, giving the first and second vector minima naturally, regardless of input norms~\cite{vallee:hal-01184797}. 

Thus we define $\bar{Z}_i$ as the successive minimal vectors, forming a basis for the sublattice $\mathcal{L}_Z=\mathcal{L}(\bar{Z}_1,\bar{Z}_2)$. We now narrow down possibilities: First, given that $\bar{Z}_i\equiv a_i\bar{S}\bmod p$ for some $a_i\in\mathbb{I}_p$, along with the linear independence of $\bar{S}$ and $\bar{K}$ but also $\bar{Z}_i\in\mathcal{L}_S$, we obtain $\bar{Z}_i=a_i\bar{S}+b_ip\bar{K}$.

Though $b_i=0$ is a possibility, in which case this theorem has already succeeded, we rather assume that $\bar{S}\neq\bar{Z}_i$ for $i=1,2$. Assured that $\{\bar{Z}_1,\bar{Z}_2\}=LLL(M_{\mathcal{Y}})$, we thus seek to abstractly describe $\bar{Z}_1,\bar{Z}_2$ by minimizing the general form of $a\bar{S}+pb\bar{K}\in\mathcal{L}_Z$. 

We begin assuming that $c_1\bar{S}+c_2\bar{K}\not\equiv0\bmod d$ for every nontrivial choice of $c_1,c_2,d\in\mathbb{N}$, and return to this possibility afterwards. This assumption ensures that no nontrivial divisors of either $S_j$, $K_j$, or some integer combination of both, disturb the following minimization equations.

Using a common fact of modular reduction $K_j=\left\lfloor \frac{rS_j}{t}\right\rfloor=\frac{rS_j}{t}-e_j\in\mathbb{Z}$ for some $e_j\in[0,1)_\mathbb{Q}$, coefficientwise we get
\begin{equation}\label{mincoeff}
aS_j+pbK_j=aS_j+pb\left(\frac{rS_j}{t}-e_j\right)=\left(a+b\frac{pr}{t}\right)S_j-pbe_j.
\end{equation}
Without loss of generality, we can take $a\geq1$ and $b\leq-1$ since having both $a,b\geq1$ will always increase the norm for any sum of $S_j,K_j\in\mathbb{Z}^+$ and reflections by $-1$ are linearly equivalent.

As $pe_j\sim p^{-1}$ and $(pr/t)\sim p$ with $a\in\mathbb{I}_p$ we minimize Equation~\eqref{mincoeff} by allowing $b$ to be absolutely norm-minimizing, that is, $b=-1$. We can then begin minimizing $a$ by closing the fractional gap, with $a=\left\lfloor\frac{pr}{t}\right\rfloor$. Hence letting $\Delta=\frac{pr}{t}-\left\lfloor\frac{pr}{t}\right\rfloor<1$, we obtain
\begin{align*}
aS_j-pK_j&=\left(\left\lfloor\frac{pr}{t}\right\rfloor-\frac{pr}{t}\right) S_j+pe_j=-\Delta S_j+pe_j \in\mathbb{Z},
\end{align*}
which is of less magnitude than $S_j$. But if $S_j-|\Delta S_j-pe_j|$ is not itself the minimal difference with $S_j$ there must also be some maximal $m\in\mathbb{Z}^+$ such that $a'=-m+\left\lfloor\frac{pr}{t}\right\rfloor$ gives the properly minimal coefficient
\begin{align*}
a'S_j-pK_j&=-[\Delta+m] S_j+pe_j\in\mathbb{Z}.
\end{align*}
Statistical variation among the indices $j$ disturbing this total norm-minimization is essentially nullified by the near parallel nature of $\bar{S}$ and $\bar{K}$ described in Theorem~\ref{thm:secretlattice}. Hence, along with $b_1=b_2=-1$, the proximate $a_1=-m+\left\lfloor\frac{pr}{t}\right\rfloor$ and $a_2=a_1+1$ are our absolutely minimizing coefficients for $||a_i\bar{S}+pb_i\bar{K}||$. In which case, with complete coefficientwise equality, $\bar{S}=\bar{Z}_1-\bar{Z}_2$. 

Now, whenever $n_1\bar{S}+n_2\bar{K}\equiv0\bmod d$ for nontrivial $d,n_1,n_2\in\mathbb{Z}$, we can get that $q\bar{S}\in\mathcal{L}_Z$ for some $q\in\mathbb{Q}$ with $q\neq1$ so that $\bar{S}=q_1\bar{Z}_1+q_2\bar{Z}_2$ for $q_i=\frac{n_i}{d}$. In which case, our previous equations will hold exactly, excepting that we must readjust through multiplying the $a_i$ or $b_i$ by the respective constants of $n_1$ or $n_2$, likewise multiplying the entire sum by $d$ if $n_1\neq0$. 

In which case, we observe that $q_1,q_2\in\mathbb{Q}\setminus\mathbb{Z}$ are unique and fixed representation constants for $\bar{S}\in\mathrm{span}_\mathbb{Q}(\bar{Z}_1,\bar{Z}_2)$ where also $d\bar{S}=n_1\bar{Z}_1+n_2\bar{Z}_2$. Hence $d$ must be the greatest common divisor of the righthand sum, and so looking again to Equation~\eqref{pgcd}, using the minimal 32-bit $p$ we compute the probability of such representation as $\mathcal{P}_{\gcd\leq4\log\log p}\geq0.93$ that tends to 1 as $p\rightarrow\infty$. Moreover, by the equivalence equation above $n_1$ and $n_2$ can be taken modulo $d$, so that $|n_1|,|n_2|\in[1,d)_\mathbb{Z}\subseteq[1,4\log\log p)_\mathbb{Z}$, thus satisfying the stated bounds.   
\end{proof}

Let $\mathbf{minsolution}(\mathcal{B},W)$ be any efficient implementation of the process which gives a Euclidean minimal element in $\mathcal{L}(\mathcal{B})\cap\mathcal{L}(W)$ for any finite $W\subset\mathbb{Z}^6$, if such an element exists. This can be determined as by the logic of Theorem~\ref{thm:Zrec}, which we now implement as Algorithm~\ref{asp}, denoted $\mathcal{A}_{FC\bar{S}}$.

\begin{algorithm}[h]
\SetKwInOut{Input}{input}\SetKwInOut{Output}{output}
\caption{$\mathcal{A}_{FC\bar{S}}$, Finding Candidates for $\bar{S}$}\label{asp}
\Input{Equivalent secret vector $\bar{\Theta}$,  echelon basis $\mathcal{B}_E$}
\Output{Secret key $sk\in\mathcal{SK}_{HPPK}$}
        $\mathcal{Y}=\mathcal{Z}=\emptyset$\;
        \For{$j=1,...,6$}{
            \For{$k=1,...,5$}{
            $\epsilon_k\stackrel{\$}{\leftarrow}\mathbb{F}_p$\;
            $\bar{X}_{\epsilon_k}=I(\epsilon_k\bar{\Theta})$\;   
            $\bar{Y}=\mathbf{minsolution}(\mathcal{B}_E,\{\bar{X}_{\epsilon_1},...,\bar{X}_{\epsilon_5}\})$\;
            $\mathcal{Y}=\mathcal{Y}\cup\{\bar{Y}\}$\;
            }
          }  
    $(\bar{Z}_1,\bar{Z}_2)=LLL(\mathcal{Y})$\; \For{$d\in[1,4\log\log p]_\mathbb{Z}$}{  
    \For{$\pm n_1,\pm n_2,\in[0,4\log\log p]_\mathbb{Z}$}{
    $\bar{S}'=\frac{n_1}{d}\bar{Z}_1+\frac{n_2}{d}\bar{Z}_2$\;
    \If{$\bar{S}'\in\mathbb{I}_p^6$}{
    $\mathcal{Z}\cup\{\bar{S}'\}$\;}
    } }  
    \Return{$\mathcal{Z}$\;}
\end{algorithm}

\subsection{Finalizing the LRA}\label{sec:finsteps}
This section covers point 5 from the overview, along with the completed algorithmic description of the LRA. 

We now give our result for acquiring the remaining components of the secret key.

\begin{lem}\label{MCRlem}
\textbf{(Recovering Modular Constants)} With $\bar{S},U_5,\bar{P}$, recovering $r,t$ is trivially assured.
\end{lem}
\begin{proof}
Assuming a usable choice of $\bar{S}$ as $U_5\bullet\bar{S}=t$ by Theorem~\ref{thm:discrimLLL}, $t$ can be acquired directly. We next take advantage of the public key equation $\bar{P}=r\bar{S}\bmod t$ by choosing some $S^X_j$ with $\gcd(S_j,t)=1$, expecting by~\cite{CHIDAMBARASWAMY1987237} that $\gcd(S_j,t)=1$ for every $1\leq j\leq 6$ with probability $\mathcal{P}=1-(1-\frac{\pi^2}{6})^6\geq0.928$. We then invert as $r=S_j^{-1}P_j\bmod t$. 
\end{proof}

Let $\mathbf{xcgdinv}(m,n):\mathbb{Z}^2\rightarrow\mathbb{Z}$ be any implementation of the extended Euclidean algorithm that, for $am+bn=1$ returns the canonical positive representative for $a$ as the inverse of $m$ modulo $n$. The following Algorithm~\ref{amvr} describes our implementation.

\begin{algorithm}[h]\label{amvr}
\SetKwInOut{Input}{input}\SetKwInOut{Output}{output}
\caption{$\mathcal{A}_{MCR}$, Modular Constant Recovery}
\Input{Candidate secret vector $\bar{S}'\in\mathbb{Z}^6$, scaling vector $U_5$}
\Output{Candidate modular constants $r',t'\in\mathbb{Z}$}
$t'=U_5\bullet\bar{S}'$\;
\For{$j=1,...,6$}{
\If{$\gcd(S'_j,t')=1$}{$r'=\mathbf{xcgdinv}(S_j',t)\cdot P_j\bmod t'$\;
\Return{$(r',t')$\;}
}
}
\end{algorithm}

We afterwards test $r'^X\bar{S}'^X\bmod t'^X=\bar{P}^X$ for added confirmation. We now formally define our complete Lattice Reconstitution Attack as Algorithm~\ref{a1}, or $\mathcal{A}_{LRA}$, then complete our theoretical demonstrations of its merits as the following Theorem~\ref{thmLRA}. 

\begin{algorithm}[h]
\SetKwInOut{Input}{input}\SetKwInOut{Output}{output}
\caption{$\mathcal{A}_{LRA}$, the Lattice Reconstitution Attack}\label{a1}
\Input{HPPK public key $pk=(\bar{P}^L,\bar{P}^R)\in\mathcal{PK}_{HPPK}$}
\Output{Full secret key $sk=(\Psi^L,h^L,t^L,\Psi^R,h^R,t^R)\in\mathcal{SK}_{HPPK}$}
    \For{$X\in\{L,R\}$}{
    $(\mathcal{B}_E^X,U_5^X)=\mathcal{A}_{DMR}(\bar{P}^X)$\;
    $\mathcal{T}^X=\mathcal{A}_{FC\Theta}(\mathcal{B}_E^X)$\;}    
    $(\bar{\Theta}^L,\bar{\Theta}^R)=\mathcal{A}_{FT\Theta }(\mathcal{T}^L,\mathcal{T}^R)$\;
    \For{$X\in\{L,R\}$}{
    $\mathcal{K}^X=\emptyset$\;
    $\mathcal{Z}=\mathcal{A}_{FC\bar{S}}(\mathcal{B}_E^X,\bar{\Theta}^X)$\;
    \For{$\bar{S}'\in\mathcal{Z}$}{
    $(r',t')=\mathcal{A}_{MCR}(\bar{P}^X,\bar{S}',U_5^X)$\;
    \If{$\mathcal{E}(\pi(\bar{S}'),r',t')=\bar{P}^X$}{
    $h'=\mathbf{xgcdinv}(r',t')$\;
    $\bar{V}^X=(\pi(S'),h',t')$\;}}}
    \Return{$(\bar{V}^L,\bar{V}^R)$\;}
\end{algorithm}

\begin{thm}\label{thmLRA}
\textbf{(The LRA)} Algorithm~\ref{a1}, $\mathcal{A}_{LRA}$, succeeds vs the HPPK KEM with probability $\mathcal{P}_{LRA}\geq0.86$ tending to 1 as $p\rightarrow\infty$ in computational time $\mathcal{O}((\log p)^3)$ and memory $\mathcal{O}(\log p)$.
\end{thm}
\begin{proof}
Regarding success probability, we observe that every lemma and theorem hitherto has been deterministic, with the exception of Theorem~\ref{thm:Zrec}. As its conditions must be satisfied for both independent key-halves, the LRA succeeds in finding $\bar{S}^X\in\mathcal{Z}^X$ for $X\in\{L,R\}$ with a lower bound of $\mathcal{P}_{LRA}=\left(\mathcal{P}_{\bar{S}\in\mathcal{Z}}\right)^2\geq0.86$ which also asymptotically increases to 1 with increase in $p$.

We make the final observation that there may be equivalent secret keys, but that any which encrypts to the public key is sufficient, though by Theorem~\ref{thm:Zrec} we at least have the exact correct answer within all of our specified limits.

For complexity, enumerating through descriptions of $\mathcal{A}_{DMR},\mathcal{A}_{\Theta P}$ and so forth, one might take pause only at the LLL algorithm in $\mathcal{A}_{DMR}$ and $\mathcal{A}_{FC\bar{S}}$ as potentially challenging. However, the LLL algorithm increases in complexity proportionally to $(\log p)^3$ with $p$ being applied to, at worst, $6\times6$ matrices. Otherwise, all our  sub-algorithms (like Gauss-Jordan reduction or finding polynomial greatest common divisors) have their supra-logarithmic parameters constant for every $p$. Hence, ultimately, each increases only proportionally to the complexity of standard integer operations of multiplication and addition, being $\mathcal{O}((\log p)^2)$; see~\cite{knuth97} for reference. 

The final step of Theorem~\ref{thm:Zrec} likewise requires us to search among at most $16(\log\log p)^4$ possibilities for $\bar{S}$ with more integer operations of $\mathcal{O}((\log p)^2)$, altogether no more complex asymptotically than $\mathcal{O}((\log p)^3)$.

Moreover, given we have a small, finite number of algorithmic subcomponents that execute all internal operations a small, finite number of times, and each with no greater complexity than the LLL with $\mathcal{O}((\log p)^3)$, they likewise sum to a final computational complexity of $\mathcal{O}((\log p)^3)$.

Regarding memory, all components use a small, constantly bounded number of objects. At its heaviest step the LRA holds the (rather superfluous) 105 vectors of $\mathcal{N}$, to execute $\mathbf{echelonform}(\mathcal{N})$ with $\mathcal{N}\subset\left(-2^5p^2,2^5p^2\right)^6_\mathbb{Z}$ the integer interval. Hence memory increases only as $\log p$, giving an asymptotic space complexity of $\mathcal{O}(\log p)$. 
\end{proof}

We remark that none of the remediations for Proposition~\ref{thm:HppkLLLKMA} provide proper response against the LRA. One can see the insubstantial complexity added by a four-times increase of the bit-length of $p$ reflected in Table~\ref{table1}. Verily one cannot expect much help here given the $\mathcal{O}((\log p)^3)$ complexity of the LRA. 

Moreover, for any increase of the number of noise variables $i$ above 2, the attacker can begin by dismissing any added polynomial terms for $\Psi_7^X,\Psi_8^X,\Psi_9^X$, etc, recovering them later once obtaining $r^X,t^X$ from the original $\Psi_1^X,...,\Psi_6^X$ by. All required symmetries for the LRA are contained within the secret polynomial coefficients relating to any two noise variabes.

Whereas, lastly, we might increase $m=\deg(\hat{\delta}_i(x))$, but even with $m=25000$ the LRA executing the LLL algorithm has $n=50002$ and so asymptotic complexity about $50002^6(\log p)^3\approx 2^{128}$ for 32-bit $p$, only NIST level 1 and consuming massive memory. 

Indeed we can expect no such combination of these strategies to have much greater effect.

\section{Conclusion and Further Research}\label{sec5}
The LRA highlights a serious vulnerability  of the HPPK KEM, though we retain faith that further investigations into our attack's method will allow the development of a provably secure KEM variant. Particularly, in finding some manner of making the factorization of $\Psi^L,\Psi^R$ inaccessible from the public $P^L,P^R$, except by guessing.

One promising mitigation strategy involves double-layered internal encryption, in which we have now two hidden modular constant pairs $r^X_1,r^X_2$ and $t^X_1,t^X_2$ for $X\in\{L,R\}$. In this case, our public polynomials become $P^X=r^X_2\left[r^X_1 I(\Psi^X)\bmod t^X_1\right]\bmod t^X_2$. While its full details are beyond the scope of this work, we believe the so-called Double-Encrypted HPPK resists the LRA and all previously mentioned attacks $-$ albeit demanding further and extensive investigations to show its overall resilience in the post-quantum setting. 

With the contrary interest of broadening our cryptanalysis, there is much within the LRA that may be adapted towards key-recovery attacks for other knapsack cryptosystems. With at least academic interest, it can be applied to the Merkle-Hellman PKC~\cite{MerkleHellman}. Our discriminator matrix, in particular, is adaptable to such circumstances. There is also the further question of how, if at all, the LRA applies to the HPPK Digital Signature scheme.

We might also render our probabilistic considerations more precise, to truly test the limits of the LRA's applicability.

\bibliography{sn-bibliography}

@article{RSA78,
  author    = {Ronald L. Rivest and Adi Shamir and Leonard M. Adleman},
  title     = {A Method for Obtaining Digital Signatures and Public-Key Cryptosystems},
  pages     = {120--126},
  year      = {1978},
  journal   = {Communications of the ACM},
  volume    = {21},
  number    = {2},
  publisher = {ACM New York, NY, USA}
}

@article{danielsgcds,
author = {Gao, Zhicheng and Panario, Daniel},
title = {Degree distribution of the greatest common divisor of polynomials over $\mathbb{F}_q$},
journal = {Random Structures \& Algorithms},
volume = {29},
number = {1},
pages = {26-37},
year = {2006}
}

@INPROCEEDINGS{shor-1994,
  author={Shor, P.W.},
  booktitle={Proceedings 35th Annual Symposium on Foundations of Computer Science}, 
  title={Algorithms for quantum computation: discrete logarithms and factoring}, 
  year={1994},
  volume={},
  number={},
  pages={124-134}}

@INPROCEEDINGS{Shamirbreak,
  author={Shamir, Adi},
  booktitle={23rd Annual Symposium on Foundations of Computer Science (sfcs 1982)}, 
  title={A polynomial time algorithm for breaking the basic {M}erkle-{H}ellman cryptosystem}, 
  year={1982},
  volume={},
  number={},
  pages={145-152}}

@ARTICLE{MerkleHellman,
  author={Merkle, R. and Hellman, M.},
  journal={IEEE Transactions on Information Theory}, 
  title={Hiding information and signatures in trapdoor knapsacks}, 
  year={1978},
  volume={24},
  number={5},
  pages={525-530}}

@misc{NIST8413,
	author        = {{NIST}},
	title         = "Status Report on the Third Round of the {NIST} Post-Quantum Cryptography Standardization Process",
	url =    "https://csrc.nist.gov/publications/detail/nistir/8413/final",
	month = {July},
	year          = "2022"
}

@ARTICLE{Shannon,

  author={Shannon, C. E.},

  journal={The Bell System Technical Journal}, 

  title={Communication theory of secrecy systems}, 

  year={1949},

  volume={28},

  number={4},

  pages={656-715}}

@misc{NIST-AES,
	author        = "NIST",
	title         = "Advanced Encryption Standard ({AES})",
	url =    "https://nvlpubs.nist.gov/nistpubs/FIPS/NIST.FIPS.197-upd1.pdf",
	month = {May},
	year          = "2023"
}

@book{knuth97,
  author = {Knuth, Donald E.},
  publisher = {Addison-Wesley},
    address ={Boston, MA},
  series = {Addison-Wesley Series in Computer Science and Information Processing},
  title = {The Art of Computer Programming: Vol. 2 Seminumerical Algorithms},
  year = {1969}
}

@inproceedings{coronpolynomialtime,
author = {Coron, Jean-S\'{e}bastien and Gini, Agnese},
title = {A Polynomial-Time Algorithm for Solving the Hidden Subset Sum Problem},
year = {2020},
isbn = {978-3-030-56879-5},
publisher = {Springer-Verlag},
address = {Berlin, Heidelberg},
booktitle = {Advances in Cryptology – CRYPTO 2020: 40th Annual International Cryptology Conference, CRYPTO 2020, Santa Barbara, CA, USA, August 17–21, 2020, Proceedings, Part II},
pages = {3–31},
numpages = {29},
location = {Santa Barbara, CA, USA}
}

@InProceedings{phongorthog,
author="Nguyen, Phong
and Stern, Jacques",
editor="Kaliski, Burton S.",
title="Merkle-{H}ellman revisited: A cryptanalysis of the {Q}u-{V}anstone cryptosystem based on group factorizations",
booktitle="Advances in Cryptology --- CRYPTO '97",
year="1997",
publisher="Springer Berlin Heidelberg",
address="Berlin, Heidelberg",
pages="198--212",
isbn="978-3-540-69528-8"
}

@article{quvans,
author = {Qu, Ming and Vanstone, S.},
year = {1994},
month = {January},
pages = {291-308},
title = {The knapsack problem in cryptography},
volume = {168},
isbn = {9780821851838},
journal ={Contemporary Mathematics}
}

@inproceedings{phonglowweight,
  title={Adapting Density Attacks to Low-Weight Knapsacks},
  booktitle={Advances in Cryptology - ASIACRYPT 2005, 11th International Conference on the Theory and Application of Cryptology and Information Security, Chennai, India, December 4-8, 2005, Proceedings},
  series={Lecture Notes in Computer Science},
  publisher={Springer},
  address = {Berlin, Heidelberg},
  volume={3788},
  pages={41-58},
  url={https://iacr.org/archive/asiacrypt2005/041/041.pdf},
  author={Nguyen, Phong and Stern, Jacques},
  year=2005
}

@article{mcmullenlattice,
author = {McMullen, Peter},
title = {Determinants of Lattices induced by Rational Subspaces},
journal = {Bulletin of the London Mathematical Society},
volume = {16},
number = {3},
pages = {275-277},
year = {1984}
}

@article{abrams2004,
author = {Abrams, Aaron and Landau, H. and Landau, Z. and Pommersheim, James and Zaslow, Eric},
year = {2007},
month = {02},
pages = {107--118},
title = {Random Multiplication Approaches Uniform Measure in Finite Groups},
volume = {20},
journal = {Journal of Theoretical Probability}}

@misc{NIST-HQC,
	author        = "NIST",
	title         = "Status Report on the Fourth Round of the {NIST} Post-Quantum Cryptography Standardization Process",
	url =    "https://nvlpubs.nist.gov/nistpubs/ir/2025/NIST.IR.8545.pdf",
	month = {March},
	year          = "2025"
}

@inproceedings{vallee:hal-01184797,
  TITLE = {{Lattice reduction in two dimensions: analyses under realistic probabilistic models}},
  AUTHOR = {Vall{\'e}e, Brigitte and Vera, Antonio},
  BOOKTITLE = {{DMTCS Proceedings}},
  ADDRESS = {Juan les Pins, France},
  EDITOR = {Jacquet, Philippe},
  PUBLISHER = {{Discrete Mathematics and Theoretical Computer Science}},
  SERIES = {DMTCS Proceedings},
  VOLUME = {DMTCS Proceedings vol. AH, 2007 Conference on Analysis of Algorithms (AofA 07)},
  PAGES = {197-234},
  YEAR = {2007},
    HAL_ID = {hal-01184797},
  HAL_VERSION = {v1},
}

@article{CHIDAMBARASWAMY1987237,
title = {On the probability that the values of $m$ polynomials have a given g.c.d.},
journal = {Journal of Number Theory},
volume = {26},
number = {3},
pages = {237-245},
year = {1987},
issn = {0022-314X},
author = {J. Chidambaraswamy and R. Sitaramachandrarao},
}

@article{LLL-LD,
author = {Pohst, Michael},
year = {1987},
month = {08},
pages = {123-127},
title = {A Modification of the {LLL} Reduction Algorithm.},
volume = {4},
journal = {Journal of Symbolic Computation}
}

@misc{NIST-MLKEM,
	author        = {{NIST}},
	title         = "Module-Lattice-Based
Key-Encapsulation Mechanism Standard
",
	url =    {https://doi.org/10.6028/NIST.FIPS.203},
	month = {August},
	year          = "2024"
}

@article{kuang2023-HPPK-KEM,
   title={Homomorphic polynomial public key encapsulation over two hidden rings for quantum-safe key encapsulation},
   author={Randy Kuang and Maria Perepechaenko },
   journal = {Quantum Information Processing},
   year = {2023},
   pages = 315,
   volume = {22},
   IS=8
}

@misc{SIDH-broken1,
     title = {Breaking {SIDH} in polynomial time},
    author = {Damien Robert}, 
      howpublished = {Eurocrypt 2023},
      url = {https://eprint.iacr.org/2022/1038}
}

@misc{SIDH-broken,
      author = {Wouter Castryck and Thomas Decru},
      title = {An efficient key recovery attack on {SIDH}},
      howpublished = {Eurocrypt 2023},
      url = {https://eprint.iacr.org/2022/975}
}

@misc{KYBER, 
    author = {Avanzi, Roberto and Bos, Joppe and Ducas, Léo and Kiltz, Eike and Lepoint, Tancrède and Lyubashevsky, Vadim  and Schanck, John M. and Schwabe, Peter and Seiler, Gregor and Stehlé Damien},
    title = {{CRYSTALS-KYBER}},
    url ={https://csrc.nist.gov/projects/post-quantum-cryptography/round-3-submissions},
    publisher = {{National Institute of Standards and Technology}},
    year = {2020}
}

@article{LLL,
author = {Lenstra, {\relax A.K} and Lenstra, {\relax H.W. Jr} and Lovász, L.},
journal = {Mathematische Annalen},
pages = {515-534},
title = {Factoring Polynomials with Rational Coefficients.},
volume = {261},
year = {1982},
}

@book{natcomp,
author = {Moore, Cristopher and Mertens, Stephan},
title = {The Nature of Computation},
year = {2011},
isbn = {0199233217},
publisher = {Oxford University Press, Inc.},
address = {USA}
}

@inbook{saber,
author = {D’Anvers, Jan-Pieter and Karmakar, Angshuman and Sinha Roy, Sujoy and Vercauteren, Frederik},
publisher = {Africacrypt},
address={Marrakesh, Morocco},
year = {2018},
month = {04},
pages = {282-305},
title = {Saber: Module-LWR Based Key Exchange, CPA-Secure Encryption and CCA-Secure KEM},
isbn = {978-3-319-89338-9}
}

@InProceedings{smaug,
author="Cheon, Jung Hee
and Choe, Hyeongmin
and Hong, Dongyeon
and Yi, MinJune",
editor="Carlet, Claude
and Mandal, Kalikinkar
and Rijmen, Vincent",
title="SMAUG: Pushing Lattice-Based Key Encapsulation Mechanisms to the Limits",
booktitle="Selected Areas in Cryptography -- SAC 2023",
year="2024",
publisher="Springer Nature Switzerland",
address="Cham",
pages="127--146",
isbn="978-3-031-53368-6"
}

@Article{elgamal,
AUTHOR = {Amirkhanova, Dana Sairangazhykyzy and Iavich, Maksim and Mamyrbayev, Orken},
TITLE = {Lattice-Based Post-Quantum Public Key Encryption Scheme Using {E}l{G}amal’s Principles},
JOURNAL = {Cryptography},
VOLUME = {8},
YEAR = {2024},
NUMBER = {3},
ARTICLE-NUMBER = {31},
ISSN = {2410-387X},
}

@article{kuang2024-hppk-ds,
AUTHOR = { Kuang, R and Perepechaenko, M and Sayed, M and Lou, D},
TITLE = {Homomorphic Polynomial Public Key with {B}arrett Transformation for Digital Signature},
JOURNAL = {Academia Quantum},
VOLUME = {1(1)},
YEAR = {2024},
NUMBER = {1}}

@article{mstamplll,
author = {Mark Stamp},
title= {Lattice Reduction Attack on the Knapsack},
url={https://www.cs.sjsu.edu/faculty/stamp/papers/topics/topic16/Knapsack.pdf}}

@misc{LRAhppksage,
author={Johnson, Daniel and Panario, Daniel and Kuang, Randy},
title= {Lattice Reconstitution Attack versus {HPPK}, {S}age{M}ath Code},
year ={2025},
url={https://github.com/dejohnson86/lra-hppk}}

\end{document}